\documentclass[11pt,a4paper]{amsart}
\usepackage[utf8]{inputenc}
\usepackage[T1]{fontenc}
\usepackage{amsmath,amssymb,amsthm,mathtools}
\usepackage[margin=2.6cm]{geometry}
\usepackage{booktabs,array}
\usepackage[colorlinks,linkcolor=blue,citecolor=blue,urlcolor=blue]{hyperref}
\usepackage{enumerate}

\newtheorem{theorem}{Theorem}[section]
\newtheorem{proposition}[theorem]{Proposition}
\newtheorem{lemma}[theorem]{Lemma}
\newtheorem{corollary}[theorem]{Corollary}
\newtheorem{conjecture}[theorem]{Conjecture}
\theoremstyle{definition}
\newtheorem{definition}[theorem]{Definition}
\newtheorem{hypothesis}[theorem]{Assumption}
\theoremstyle{remark}
\newtheorem{remark}[theorem]{Remark}
\numberwithin{equation}{section}

\newcommand{\R}{\mathbb{R}}
\newcommand{\C}{\mathbb{C}}
\newcommand{\Op}{\Omega_+}
\newcommand{\Om}{\Omega_-}
\newcommand{\cA}{\mathcal{A}}
\newcommand{\cG}{\mathcal{G}}
\newcommand{\cD}{\mathcal{D}}
\newcommand{\cO}{\mathcal{O}}
\newcommand{\cU}{\mathcal{U}}
\newcommand{\ii}{\mathrm{i}}
\newcommand{\ee}{\mathrm{e}}
\newcommand{\dd}{\mathrm{d}}
\newcommand{\re}{\operatorname{Re}}
\newcommand{\im}{\operatorname{Im}}
\newcommand{\ran}{\operatorname{ran}}
\newcommand{\dom}{\operatorname{dom}}
\newcommand{\supp}{\operatorname{supp}}
\newcommand{\tr}{\gamma}
\newcommand{\ip}[2]{\langle #1,#2\rangle}
\newcommand{\ipG}[2]{\langle #1,#2\rangle_{\Gamma}}
\newcommand{\Lc}{L^2_{\rm comp}}

\title[Resonances of leaky MIT Bags]{Resonances of leaky MIT Bags}
\date{\today}

\begin{document}

\author{Pavel Exner}

\address{{Doppler Institute for Mathematical Physics and Applied Mathematics, Czech Technical University, B\v rehov{\'a} 7, 11519 Prague}
{\rm and} {Department of Theoretical Physics, Nuclear Physics Institute, Czech Academy of Sciences, 25068 \v{R}e\v{z} near Prague, Czechia}
}

\begin{abstract}
We consider the Dirac operator in $\R^d$, $d=2,3$, massive or massless, with a $\delta$-interaction of electrostatic, Lorentz scalar and (anomalous) magnetic type supported by a closed loop/surface $\Gamma=\partial\Omega$. On the hyperboloid $\eta^2-\tau^2-\lambda^2=-4$ the shell is impenetrable and the operator splits into generalized MIT bag operators in $\Omega$ and its complement. We introduce a parameter $\theta$ in which the transmission condition is linear and derive a Krein-type resolvent formula in terms of two Poincar\'e--Steklov maps. Using its analytic continuation, we prove that (i) for every $\theta\neq0$ there are neither embedded eigenvalues nor real resonances; (ii) each simple bag eigenvalue $E$ embedded in the exterior continuum turns, for small $\theta$, into exactly one simple resonance $z(\theta)=E+\theta^2a_2+\theta^4a_4+\cO(\theta^6)$, analytic in $\theta^2$, with explicit $a_2,a_4$ and $\im a_2<0$ strictly; and the width obeying a Fermi golden rule in which the coupling is the boundary form $\theta\ipG{J u_+}{w_-}$ between the bag eigenfunction and the exterior scattering solutions. Using the congruence of Duran and Pankrashkin we show that the electrostatic admixture amounts to a Lorentz boost in the $(z,m)$-plane. Finally, we compare these results with the mass-barrier model of Dumant and recover his characteristic equation in case of spherical shells with the decay rate estimate improved.
\end{abstract}

\maketitle
\tableofcontents

%%%%%%%%%%%%%%%%%%%%%%%%%%%%%%%%%%
\section{Introduction and results}

In this paper we are dealing with resonances of Dirac operators coming from nearly confining $\delta$-shell inter\-actions regarded as perturbations of the generalized MIT Bag models.

%%%%%%%%%%%%%%%%%%%%%%%
\subsection{Background}

The concept of Dirac operator with a singular interaction supported by a manifold of codimension one goes back to the paper \cite{DES} where it was a sphere and the problem was treated by expansion to partial waves; it was noted that, unlike the Schr\"odinger case, there are nonzero values of the electrostatic and Lorentz scalar couplings strengths, namely those satisfying $\eta^2-\tau^2=-4$, for which the shell interaction becomes impenetrable splitting the system into independent parts. After being dormant for more that two decades, the problem attracted  attention again; the general theory was initiated by Arrizabalaga, Mas and Vega \cite{AMV1,AMV2}, who found that the impenetrability condition remains valid for general surfaces, and it was developed by others using boundary triples, Krein formul{\ae} and layer potentials, in dimension three \cite{BEHL1,BEHL2,BH,Ben,HOBP,Mas,MP1,OBV}, as well as one \cite{BHSS}, two \cite{BHOP,BHT,CLMT} and general \cite{Rab}; see also the survey \cite{OBP}, and \cite{BH,BCF} for the other important case, the critical strength $\eta^2-\tau^2=4$.

At the confining couplings the two split parts are Dirac operators with the (generalized) MIT bag boundary conditions \cite{ALTR,AMSV,BFHS,BHM,BFSV,BKMP,DM} whose boundary maps were studied in \cite{BBZ}; the `bag' naturally refers to the motion in a bounded region -- proposed as a model of quark confinement in \cite{CJJTW} following the original, mathematically incorrect suggestion by Bogoliubov, Jr. \cite{Bog}. The spectrum of such a divided operator consists of the `interior' eigenvalues embedded in the spectrum of the exterior part; changing the matching condition parameters slightly one can expect that they give rise to long living resonances. This is the question we address in this paper. To the best of our knowledge, it has not been discussed as a mathematical problem; from the physics view point of view the results are not likely to change the perception of quark dynamics -- in fact, they would be in conflict with their confinement as the counterpart to their asymptotic freedom \cite{GW73,Po73} -- but they may certainly play role in two dimensions where the Dirac equation is used to describe the effective dynamics of quantum dots \cite{KNNS,KNS}.

The objects involved in our analysis have been studied intensely. The MIT bag as an infinite mass limit is treated in \cite{ALMR,BCLS,MOP,SV}, and the approximation of shells by squeezed potentials, with the characteristic renormalization of the couplings, in \cite{BHS1,BHS2,CLMT,MP2,SL,Zr1,Zr2}; scattering theory for Dirac shells, limiting absorption and scattering matrix can be found is in \cite{BHMP}. The operators with different pairs of coupling constants are not completely independent: Duran and Pankrashkin \cite{DP} hightlighted a constant-matrix \emph{congruence} $A\mapsto B_tAB_t$, $B_t=\ee^{t\beta/2}$, which shifts the couplings along the hyperbolas $\eta^2-\tau^2=\mathrm{const}\ne0$ \cite[Thm.~3.1]{DP} and transfers self-adjointness, with the same Sobolev regularity of the domain, and infinite-mass limits between generalized bags \cite[Cor.~3.2, Lemma~4.1, Thm.~4.5]{DP}; as they point out, the transform appeared implicitly in \cite{DM,PVdB}. These papers, however, do not discuss spectra or resonances; eigenvalue curves associated with the congruence were discussed in \cite{AMSV}.

Resonances of Dirac operators have been studied mostly for smooth potentials by complex scaling and semiclassical methods \cite{ABN,BaHe,IK,Kho,Par1,Par2,Seb}. Recently Dumant, having defined them by meromorphic continuation for compactly supported perturbations and exterior MIT bags, proved the absence of real resonances \cite{Dum1}, identified them with eigenvalues of distorted operators \cite{Dum2}, and in the subsequent paper \cite{Dum3} he studied them in the infinite mass limit.  In the physics literature, quasi-bound states of Dirac particles in mass-barrier or contact potential traps are usually considered in the circular situation which allows for the partial wave decomposition as, e.g., in \cite{LSNN,MMP}. For comparison, let us mention the Schr\"odinger case, when resonances created by thin barriers are well understood \cite{AGS,DMW,EF,Gal}. An example of the tunneling mechanism turning eigenvalue of a decoupled part of the Hamiltonian into a resonance with a Fermi-rule width was given in \cite{EK}; the general perturbative picture is that of \cite{Hun,Sim}.

%%%%%%%%%%%%%%%%%%%%%%%%%%%%%%%%%%%%%%
\subsection{Setting}\label{ss:setting}

Let $\Op=\Omega\subset\R^d$ with $d=2,3$ be bounded and open with $C^\infty$ boundary $\Gamma$, let further $\Om=\R^d\setminus\overline{\Omega}$ be \emph{connected}, and denote by $\nu$ the unit normal pointing out of $\Op$. Consider the Hermitian matrices $\alpha_1,\dots,\alpha_d,\beta$ regarded as involutions in $\C^n$ with $n=2$ for $d=2$ and $n=4$ for $d=3$, anticommuting in the usual way, the differential expression $D_m=-\ii\alpha\cdot\nabla+m\beta$ with $m\in\R$ and $J:=\alpha\cdot\nu$. For $f=f_+\oplus f_-$ with $f_\pm\in H^1(\Omega_\pm;\C^n)$ we denote the boundary traces by $\tr_\pm f_\pm\in H^{1/2}(\Gamma;\C^n)$; we may drop $\tr_\pm$ if there is no danger of misunderstanding. On a formal level, we consider
 % -------------- %
\begin{equation}\label{formal}
 H=D_m+V\delta_\Gamma,\qquad
 V=\eta\,I+\tau\beta+\lambda\,\ii\beta(\alpha\cdot\nu),\quad \eta,\tau,\lambda\in\R,
\end{equation}
 % -------------- %
defined as $Hf=D_mf_+\oplus D_mf_-$ on $f_\pm\in H^1(\Omega_\pm)$ and satisfying
 % -------------- %
\begin{equation}\label{tc}
 \ii J(f_+-f_-)+\tfrac12V(f_++f_-)=0\quad\text{on }\Gamma,
\end{equation}
 % -------------- %
cf.~\cite{AMV1,BEHL2,BHOP,CLMT,BHSS,DP}, where $\eta$ is the electrostatic and $\tau$ the Lorentz scalar coupling; the third term is Hermitian, equals $-\lambda(\sigma\cdot t)$ with $t$ being the unit tangent to $\Gamma$, is the magnetic shell \cite{CLMT} for $d=2$, and the anomalous magnetic shell of \cite{BHSS,Ben} for $d=3$. Throughout the paper, we assume and set
 % -------------- %
\begin{equation}\label{ass}
 \tau^2>\eta^2,\quad d_V:=\eta^2-\tau^2-\lambda^2 <0,\quad \kappa:=\tfrac12\sqrt{-d_V}\,;
\end{equation}
 % -------------- %
the key role will be played by the parameter
 % -------------- %
$$ %\begin{equation}\label{theta}
\theta:=\frac{1-\kappa}{1+\kappa}\in(-1,1),
$$ %\end{equation}
 % -------------- %
measuring the distance from the confining hyperboloid: $d_V=-4$ corresponds to $\theta=0$, and for $d_V$ close to this value we have $\theta=\frac1{16}(4+d_V)+\cO((4+d_V)^2)$.

%%%%%%%%%%%%%%%%%%%%
\subsection{Results}

Put $M:=\frac{\ii}2JV$, $S:=\kappa^{-1}M$, and $P_\pm:=\frac12(1\pm S)$. In Sec.~2 below we will  show that $S^2=1$ and that \eqref{tc} is equivalent to
 % -------------- %
\begin{equation}\label{tctheta}
 P_-f_+=\theta\,P_-f_-,\quad P_+f_-=\theta\,P_+f_+\quad\text{on }\Gamma .
\end{equation}
 % -------------- %
We write $H_\theta=H_{\theta,S}$. At $\theta=0$, we have $H_0=T_+\oplus T_-$ with the bag  operators $T_\pm f=D_mf$, $\dom T_\pm=\{f\in H^1(\Omega_\pm):P_\mp f=0\text{ on }\Gamma\}$. Our main hypothesis is Assumption~\ref{hyp} below, namely that the $T_\pm$ are self-adjoint; in Remark~\ref{rem:hyp} we review the cases in which it is known to be true (and mention when it is not). Let $k(z)=\sqrt{z^2-m^2}$, with $\im k>0$ for $\im z>0$, continued analytically to $\cD:=\C\setminus\big(\{|m|,-|m|\}-\ii[0,\infty)\big)$; resonances in $\cD$ are the poles of the continued cut-off resolvent as discussed in Sec.~3. Our main results are the following:

 % -------------- %
\begin{theorem}[no embedded spectrum]\label{thm:noemb}
Adopt Assumption~\ref{hyp} and let $\theta\in(-1,1)\setminus\{0\}$ be such that $H_\theta$ is self-adjoint (which is true for $|\theta|<\theta_1$ by
Proposition~\ref{prop:krein}, and generally in the cases (a)--(c) of Remark~\ref{rem:hyp}). Then $H_\theta$ has no eigenvalue and no resonance on $(-\infty,-|m|)\cup(|m|,\infty)$.
\end{theorem}
 % -------------- %
\begin{theorem}[pole expansion and Fermi rule]\label{thm:main}
Adopt Assumption~\ref{hyp}, and let $E$ be a simple eigenvalue of $T_+$ with $|E|>|m|$, to which a normalized eigenfunction $u_E$ corresponds, and $\psi_E:=\tr_+u_E$. Then there are a disc $\cU\ni E$ and $\theta_0>0$ such that for $0<|\theta|<\theta_0$ the operator $H_\theta$ has exactly one resonance $z(\theta)$ in $\cU$; it is a simple pole of rank one of the cut-off resolvent, holomorphic as a function of $\theta^2$, and
 % -------------- %
\begin{align}
 z(\theta)&=E+\theta^2a_2+\theta^4a_4+\cO(\theta^6),\notag\\
 a_2&=G(E),\quad G(z):=-\ii\,\ipG{J\cA_-(z)\psi_E}{\psi_E},\label{a2}\\
 a_4&=G'(E)\,G(E)-\ii\,\ipG{J\cA_-(E)\cA_+^{\rm reg}(E)\cA_-(E)\psi_E}{\psi_E},\label{a4}
\end{align}
 % -------------- %
where $\cA_\pm$ are the boundary maps of Definition~\ref{def:bmaps}, continued from $\im z>0$, and $\cA_+^{\rm reg}$ is the regular part of $\cA_+$ at $E$. Moreover,
 % -------------- %
\begin{equation}\label{width}
 \im a_2=-\tfrac12\Phi(v_E)<0, \quad \Phi(v_E)=\ipG{Jv_E}{v_E}
 =\frac kE\,\|a_E\|^2_{L^2(S^{d-1})},
\end{equation}
 % -------------- %
where $v_E$ is the outgoing solution of $(D_m-E)v=0$ in $\Om$ with $P_+v=\psi_E$ on $\Gamma$, $a_E$ its far-field pattern, and $k=k(E)$. Finally, denoting by $w^-_{\omega,e}$ the incoming scattering solutions $w^-_{\omega,e}$ of the exterior bag, cf.~Sec.~5, we have
 % -------------- %
\begin{equation}\label{fgr}
 -2\im z(\theta)=2\pi\,\theta^2\!\int_{S^{d-1}}\sum_{s=1}^{n/2}
 \big|\ipG{J\psi_E}{w^-_{\omega,e_s(\omega)}}\big|^2\varrho_E\,\dd\omega+\cO(\theta^4),
 \quad \varrho_E=\frac{|E|\,|k|^{d-2}}{(2\pi)^d},
\end{equation}
 % -------------- %
where $\{e_s(\omega)\}$ is an orthonormal basis of $\ker(k\,\alpha\cdot\omega+m\beta-E)$ and $\varrho_E$ is the free density of states.
\end{theorem}
 % -------------- %
\begin{theorem}[boost rule]\label{thm:boost}
Let $\lambda=0$, $\eta=2\rho\kappa\sinh t$, $\tau=2\rho\kappa\cosh t$ with  $\rho=\pm1$, and $B_t=\ee^{t\beta/2} = \cosh(t/2)\,I + \sinh(t/2)\,\beta$. Then $f$ solves the transmission problem, $(D_m-z)f_\pm=0$ with \eqref{tctheta} and $f_-$ outgoing, if and only if $g=B_tf$ solves the same problem for the purely Lorentz scalar interaction referring to $t=0$ with
 % -------------- %
\begin{equation}\label{boost}
 \begin{pmatrix} z'\\ m'\end{pmatrix}=
 \begin{pmatrix}\cosh t&\sinh t\\ \sinh t&\cosh t\end{pmatrix}
 \begin{pmatrix} z\\ m\end{pmatrix}
\end{equation}
 % -------------- %
in place of $(z,m)$, and the same $k$. In particular, $E$ is an eigenvalue of the generalized bag $T_{m,\Omega,t,\rho}$ iff $E\cosh t+m\sinh t$ is an eigenvalue of the (anti-)MIT bag with mass $m\cosh t+E\sinh t$.
\end{theorem}
 % -------------- %

\noindent The paper is organized as follows. Theorem~\ref{thm:boost} will be proven in the next section, Theorems \ref{thm:noemb} and \ref{thm:main} respectively in Secs.~\ref{sec:bmaps} and \ref{sec:fermi}. Sec.~\ref{sec:fullsymm} is devoted to the situation when $\Omega$ has the full rotational symmetry being a disc or a ball, and in Sec.~\ref{sec:dumant} we present a comparison with the recent result of H.~Dumant \cite{Dum3} on three dimensional Dirac resonances due to a mass barrier.

%%%%%%%%%%%%%%%%%%%%%%%%%%%%%%%%%%%%%%%%%%%%%%%
\section{Algebra of the transmission condition}
\label{sec:algebra}

Let us begin with simple properties of the operators satisfying the condition \eqref{tc} and the main assumption of the above theorems.
 % -------------- %
\begin{lemma}\label{lem:alg}
Let $M=\tfrac{\ii}{2}JV$ with $V$ given in \eqref{formal}. Then the condition \eqref{tc} is equivalent to $(1-M)f_+=(1+M)f_-$, and
 % -------------- %
\begin{equation}\label{Msq}
 M^2=-\tfrac14\,d_V,\quad M^*J=-JM .
\end{equation}
 % -------------- %
Under assumption \eqref{ass}, $S=\kappa^{-1}M$ is an involution, $P_\pm=\frac12(1\pm S)$ are complementary projections depending smoothly on $x\in\Gamma$, \eqref{tc} is equivalent to \eqref{tctheta}, and
 % -------------- %
\begin{equation}\label{iso}
 P_\pm^*\,J\,P_\pm=0 .
\end{equation}
 % -------------- %
\end{lemma}
 % -------------- %
\begin{proof}
Multiplying \eqref{tc} by $-\ii J$ and using $J^2=\mathrm{id}$ one gets the first claim. $J$~anticommutes with $\beta$ and with $\ii\beta J$, so $JVJ=\eta-X$ with $X=\tau\beta+\lambda\,\ii\beta J$, and $X^2=\tau^2+\lambda^2$ since $\beta$ and $\ii\beta J$ are anticommuting involutions; hence $M^2=-\frac14(\eta-X)(\eta+X) =-\frac14d_V$ and $S^2=\mathrm{id}$ so that $P_\pm$ are projections. Since $V=V^*$, we have $M^*J=-\frac{\ii}2VJJ=-\frac\ii2V=-JM$. Applying $P_\pm$ to $(1-\kappa S)f_+=(1+\kappa S)f_-$ gives $(1\mp\kappa)P_\pm f_+=(1\pm\kappa)P_\pm f_-$, i.e.\ \eqref{tctheta}, and the latter conversely implies \eqref{tc}. Finally,  $(1\pm S^*)J(1\pm S)=J\pm(JS+S^*J)+S^*JS=J-JS^2=0$ by \eqref{Msq}.
\end{proof}

\begin{remark}\label{rem:oblique}
The projections $P_\pm$ are in general \emph{oblique}. Indeed, writing $X=\tau\beta+\lambda\,\ii\beta J$ as in the proof above, we have $M=-\tfrac{\ii}{2}XJ +\tfrac{\ii}{2}\eta J$, where the first term is Hermitian and the second anti-Hermitian; hence $S^*=S$, and $P_\pm$ are orthogonal projections  if and only if the electrostatic component is absent, $\eta=0$. In general, the second relation in \eqref{Msq} gives only
 % -------------- %
$$ %\begin{equation}\label{Padj}
 P_\pm^*\,J=J\,P_\mp,\quad\text{i.e.}\;\; P_\pm^*=J\,P_\mp\,J ,
$$ %\end{equation}
 % -------------- %
which is equivalent to \eqref{iso}. A short computation using the fact that $\beta$ and $J$ anticommute yields
$S^*S=(4\kappa^2)^{-1}\big(\tau^2+\lambda^2+\eta^2+2\eta X\big)$, so another easy argument gives
 % -------------- %
$$
 \|S\|=\frac{\sqrt{\tau^2+\lambda^2}+|\eta|}{2\kappa},\quad
 \|P_\pm\|=\tfrac12\big(\|S\|+\|S\|^{-1}\big) =\cosh(\log\|S\|)
 =\frac{\sqrt{\tau^2+\lambda^2}}{2\kappa}\;\ge1,
$$
 % -------------- %
with equality iff $\eta=0$; for $\lambda=0$ and $\eta=2\rho\kappa\sinh t$, $\tau=2\rho\kappa\cosh t$ this is $\|P_\pm\|=\cosh t$. This is related to the fact that  the decomposition $a=P_+a+P_-a$ is a direct but not an orthogonal one in $\C^n$; the norm reflects the minimal angle between $\operatorname{ran}P_+$ and $\ker P_+=\operatorname{ran}P_-$ which depends only on the ratio of the electrostatic coupling to the combined scalar and magnetic one. The same is true for $\cG_\pm$ in Section~\ref{sec:bmaps}: only the pairings $\ipG{JP_\pm a}{P_\pm b}$ vanish, not $\ipG{P_+a}{P_-b}$. We do not use the self-adjointness of $P_\pm$ in what follows, only the fact that the projections are complementary and satisfy \eqref{iso}.
\end{remark}

The relation \eqref{iso} means that the current form $(a,b)\mapsto \ip{Ja}{b}$ vanishes on $\ran P_+$ and $\ran P_-$, in other words, that the subspaces are isotropic with respect to it; this is the only property of $S$ we will employ in Sections 4--5 when Green's formula,
 % -------------- %
\begin{equation}\label{green}
 \ip{D_mu}{w}_{\Omega_\pm}-\ip{u}{D_mw}_{\Omega_\pm}=\mp\,\ii\,\ipG{J\tr_\pm u}{\tr_\pm w}
\end{equation}
 % -------------- %
for $u,w\in H^1(\Omega_\pm)$, will be involved.
 % -------------- %
\begin{lemma}\label{lem:sym}
The operator $H_\theta$ has the following properties:
\textup{(i)} it is symmetric for every real~$\theta$, and
\textup{(ii)} for the unitary operator $U=1_{\Op}-1_{\Om}$ we have $H_{-\theta,S}=UH_{\theta,S}U^*$.
\end{lemma}
 % -------------- %
\begin{proof}
(i) By the formula \eqref{green}, $\ip{H_\theta f}{g}-\ip{f}{H_\theta g} =-\ii\ipG{Jf_+}{g_+}+\ii\ipG{Jf_-}{g_-}$. Decomposing with $P_\pm$ and using
\eqref{iso} and \eqref{tctheta}, $\ipG{Jf_+}{g_+}=\ipG{JP_+f_+}{P_-g_+}+\ipG{JP_-f_+}{P_+g_+} =\theta\ipG{JP_+f_+}{P_-g_-}+\theta\ipG{JP_-f_-}{P_+g_+}$. The same expression is obtained for $\ipG{Jf_-}{g_-}$, so the two subtract and the symmetry follows. The claim (ii) is immediate from \eqref{tctheta}.
\end{proof}

\noindent Part (ii) is the known unitary equivalence under $V\mapsto-4V/d_V$, or $\kappa\mapsto1/\kappa$, see \cite[Thm.~2.1 and Sec.~4.2]{CLMT} for $d=2$ and \cite{Mas} for the electrostatic shell in $d=3$. It forces every spectral quantity to be even in $\theta$.

 % -------------- %
\begin{hypothesis}\label{hyp}
The operators $T_\pm f=D_mf$ with $\dom T_\pm=\{f\in H^1(\Omega_\pm;\C^n):P_\mp\tr_\pm f=0\}$,
are self-adjoint in $L^2(\Omega_\pm;\C^n)$.
\end{hypothesis}

\begin{remark}\label{rem:hyp}
Assumption~\ref{hyp} is known to be valid in several situations; let us note that since bounded symmetric perturbations do not matter, the value of $m$ is irrelevant.
 % -------------- %
\begin{enumerate}[(a)]
\setlength{\itemsep}{1pt}
\item $\lambda=0$, $t=0$: these are the MIT and anti-MIT bags, where the self-adjointness on $H^1$ is proved in \cite{ALTR,BHM,OBV} for $d=3$ and \cite{BFSV} $d=2$, and for both $\Omega_\pm$. Since at $d_V=-4$ the shell operator is $T_+\oplus T_-$ by Lemma~\ref{lem:alg}, this is equivalent to its self-adjointness on $H^1(\R^d\setminus\Gamma)$, which is a particular case of the result for non-critical couplings \cite{BEHL2,BHOP}. For $d_V\neq-4$ the operator $H_\theta$ does not decouple and its self-adjointness is not a consequence of that of $T_\pm$; see Proposition~\ref{prop:krein} for small $|\theta|$ and the discussion following it.
 % -------------- %
\item $\lambda=0$, $t\neq0$: it follows from (a) by the mentioned congruence, \cite[Lemma~4.1]{DP}. Independently, for compact smooth $\Gamma$ and $H^1$ domains in any dimension it was proved by \cite{Rab}, and for compact Lipschitz $\Gamma$ with $H^{1/2}$ domains by \cite{BHSS}, as recalled in \cite[\S4.1]{DP}; for bounded convex $\Omega$ see \cite[Thm.~4.2]{DP} and \cite{Pan}, as well as \cite{AMSV,BHM,BPZ}.
 % -------------- %
\item $\lambda\ne0$: see \cite{CLMT} for $d=2$ and \cite{BHSS,Ben} for $d=3$, in the non-critical case. Alternatively, one can argue directly: under \eqref{ass} the bags satisfy the Shapiro-Lopatinskii condition \cite{GUdB}. Indeed, the solutions of the half-space model decaying into $\Omega_\pm$ at a tangential frequency $\xi$, $|\xi|=1$, have boundary values in $\ker(C\pm1)$, $C=\ii J(\alpha\cdot\xi)$, where $C$ is a Hermitian involution commuting with $\beta$ and anticommuting with $J$ and $\ii J\beta$. Since $S=\frac1{2\kappa}\big(\ii\eta J+\ii\tau J\beta+\lambda\beta\big)$, any $f\in\ran P_\pm\cap\ker(C\pm1)$ satisfies $|f|^2=\pm\ip{Sf}{f}=\pm\frac{\lambda}{2\kappa}\,\ip{\beta f}{f}$, and $|\lambda|<2\kappa$, which is equivalent to $\tau^2>\eta^2$, forces $f=0$. Moreover, by \eqref{iso} and $\dim\ran P_\pm=n/2$ we have $(J\ran P_\pm)^\perp=\ran P_\pm$, so the boundary condition coincides with its adjoint. Being elliptic, it yields $\dom T_\pm^*\subset H^1(\Omega_\pm)$, hence $T_\pm^*=T_\pm$, cf.~\cite{Rab}; thus Assumption~\ref{hyp} holds for all couplings satisfying \eqref{ass}.
 % -------------- %
\item At the boundary $|\lambda|=2\kappa$ of this region the Shapiro-Lopatinskii condition is violated; in particular, for $\eta=\tau=0$ one gets zigzag-type conditions, where Assumption~\ref{hyp} fails \cite{CLMT,DM}. However, this is not important from the viewpoint of our present purpose, since we focus on the behavior of the operator in the vicinity of the point $\theta=0$.
\end{enumerate}
\end{remark}

\noindent Under Assumption~\ref{hyp} the graph norm of $T_\pm$ dominates the $H^1$ norm by the closed graph theorem, so the resolvents $R_\pm(z):=(T_\pm-z)^{-1}$ map $L^2$ boundedly into $H^1$, the one of $T_+$ is compact, and $\chi_{\{x:|x|<R\}}(T_--\ii)^{-1}$ is compact for indicator function of a ball and every $R>0$.

The part (b) of the above remark illustrates the usefulness of the congruence mentioned in the first part of the introduction. Let us establish it in the present extended context:
 % -------------- %
\begin{proof}[Proof of Theorem~\ref{thm:boost}]
Let $\lambda=0$, then $S=\ii\rho J\beta \ee^{t\beta}=B_{-t}S_{0,\rho}B_t$ holds because $\ee^{s\beta}J=J\ee^{-s\beta}$, hence $P_\pm^{(t)}=B_{-t}P_\pm^{(0)}B_t$ and the components of $g=B_tf$ satisfy \eqref{tctheta} with $S_{0,\rho}$. Using the identities $\alpha_jB_{-t}=B_t\alpha_j$ and $(m\beta-z)\ee^{-t\beta}=m'\beta-z'$, we get
 % -------------- %
$$
 (D_m-z)f=(D_m-z)B_{-t}g=B_t\big(D_0+(m\beta-z)\ee^{-t\beta}\big)g=B_t(D_{m'}-z')g .
$$
 % -------------- %
Similarly $(m'\beta+z')B_{-t}=(m\beta+z)B_t$ gives $B_t(D_m+z)=(D_{m'}+z')B_{-t}$, so $B_t(D_m+z)G_k\ast h=(D_{m'}+z')G_k\ast(B_{-t}h)$: outgoing solutions (see Definition~\ref{def:out} below) are mapped to outgoing solutions with the same $k$, where for complex $m'$ the label `outgoing' refers to the free resolvent $(D_{m'}+z')G_k\ast$. Since $B_t$ preserves $H^1$, the last statement follows with $z=E$ real.
\end{proof}

In the notation of \cite{DP}, $T_\pm=T^{1}_{m,\Omega_\pm,t,\rho}$ with boundary condition given by eq.~(4.1) of that paper, and the congruence there, $A_{0,\eta,\tau} =B_rA_{0,\eta_0,\tau_0}B_r$ (same branch), resp.\ $-\beta B_rA_{0,\eta_0,\tau_0}\beta B_r$ (opposite branches), acts along the hyperbola at fixed $\theta$. The identity used above is the one behind $Z_{m,M,t,1}=B_tZ_{0,M,0,1}B_t+m\beta$ in the proof of \cite[Lemma~4.4]{DP}. Theorem~\ref{thm:boost} is what the congruence gives for spectra once the mass term is carried along, in contrast to \cite{DP}. In the massless case $z'=z\cosh t$, $m'=z\sinh t$ so that an electrostatic admixture acts as a mass term proportional to energy. For non-real $z$ the mass $m'$ is complex and the corresponding $t=0$ problem is a non-self-adjoint analytic family.

%%%%%%%%%%%%%%%%%%%%%%%%%%%%%%%%%%%%%%%%%%%%%%%%%%%%%%%%
\section{Analytic continuation and a Rellich-type lemma}

%%%%%%%%%%%%%%%%%%%%%%%%%%%
\subsection{Free resolvent}

Using the fact that $D_m^2=-\Delta+m^2$ we write the resolvent for $\im z>0$ as $R_0(z)=(D_m-z)^{-1}=(D_m+z)(-\Delta-k^2)^{-1}$, where $k=k(z)$, with the kernel
$(D_m+z)G_k(x-y)$, $G_k(x)=\ee^{\ii k|x|}/4\pi|x|$ for $d=3$ and $\frac\ii4H^{(1)}_0(k|x|)$ for $d=2$. On the simply connected set~$\cD$ the function $z^2-m^2$ has no zero, so $k(z)$ (as well as $\log k(z)$) can be continued holomorphically, and $R_0(z):\Lc(\R^d)\to H^1_{\rm loc}(\R^d)$ extends holomorphically to any $z\in\cD$ \cite[Chap.~3]{DZ}. For real~$E$ with $|E|>|m|$ one has $k(E)\in\R\setminus\{0\}$ and $k(E)\,E>0$.
 % -------------- %
\begin{definition}\label{def:out}
Let $z\in\cD$. A function $v\in H^1_{\rm loc}$ defined for $|x|>R_0$ is
\emph{$z$-outgoing} if $v=R_0(z)h$ for $|x|>R_1$, for some $h\in\Lc(\R^d)$ and
$R_1$.
\end{definition}
 % -------------- %

%%%%%%%%%%%%%%%%%%%%%%%%%%%%%%%%%%%
\subsection{Black-box continuation}

Consider the regions $U=\Om$ and $U=\R^d\setminus\Gamma$, and fix $R_0$ with $\overline\Omega\subset B_{R_0}$. Let $A$ be a self-adjoint operator in $L^2(U;\C^n)$ with the following properties: (B1) if $u\in\dom A$ and $\chi\in C_c^\infty(\R^d)$ equals one near $\overline{B_{R_0}}$, then $\chi u\in\dom A$, $A(\chi u)=\chi Au-\ii(\alpha\cdot\nabla\chi)u$, $(1-\chi)u\in H^1(\R^d)$ and $A((1-\chi)u)=D_m((1-\chi)u)$; (B2) every $w\in H^1(\R^d)$ supported in
$\{x:|x|>R_0\}$ belongs to $\dom A$ and $Aw=D_mw$; (B3) $\chi_{\{x:|x|<R\}}(A-\ii)^{-1}$ is compact for all~$R$.

Properties (B1) and (B2) hold for $A=T_-$ and $A=H_\theta$ by the definition of their domains, the boundary and transmission conditions, respectively, being local on
$\Gamma\subset B_{R_0}$. Under Assumption~\ref{hyp}, $T_-$ is self-adjoint and (B3) was noted at the end of Sec.~\ref{sec:algebra}. The operator $H_\theta$ is covered whenever it is self-adjoint on its domain $\dom H_\theta\subset H^1(\R^d\setminus\Gamma;\C^n)$: then its graph norm dominates the $H^1$ norm by the closed graph theorem and (B3) follows from the Rellich theorem. This is a separate requirement, not a consequence of Assumption~\ref{hyp}; as we will show, it is satisfied for $|\theta|<\theta_1$ by Proposition~\ref{prop:krein} below, and for all $\theta\in(-1,1)$ in the cases (a)--(c) listed in Remark~\ref{rem:hyp}, cf.\ the discussion following Proposition~\ref{prop:krein}.
 % -------------- %
\begin{proposition}\label{prop:bb}
For every $\varrho\in C_c^\infty(\R^d)$ and $A$ with the properties (B1)--(B3), $\varrho(A-z)^{-1}\varrho$ allows for analytic continuation from $\{z:\,\im z>0\}$ to a meromorphic family of bounded operators on $\cD$ with poles of finite rank. More precisely, there is a meromorphic family $R(z):\Lc(U)\to\dom_{\rm loc}A$ such that $(A-z)R(z)g=g$  and for every $\chi_0\in C_c^\infty$ equal to one near $\overline{B_{R_0}}$ and $g\in\Lc(U)$ we have
 % -------------- %
\begin{equation}\label{ext}
 (1-\chi_0)R(z)g=R_0(z)\big[(1-\chi_0)g+\ii(\alpha\cdot\nabla\chi_0)R(z)g\big].
\end{equation}
 % -------------- %
\end{proposition}
 % -------------- %
\begin{proof}
The argument follows \cite[Thm.~4.4]{DZ}. We choose $\chi_0,\chi_1,\chi_2\in C_c^\infty(\R^d)$, $\chi_0=1$ near $\overline{B_{R_0}}$, $\chi_{j+1}=1$ near $\supp\chi_j$, fix $z_0=\ii y$, and put
 % -------------- %
$$
 Q(z):=(1-\chi_0)R_0(z)(1-\chi_1)+\chi_2(A-z_0)^{-1}\chi_1 = Q_1(z)+Q_2(z) .
$$
 % -------------- %
For $\im z>0$, the operator $Q(z)$ defined in this way maps $L^2(U)$ into $\dom A$ by (B1), (B2), and the identities  $(1-\chi_0)(1-\chi_1)=1-\chi_1$, $\chi_2\chi_1=\chi_1$ give
 % -------------- %
\begin{equation}\label{Q(z)}
\begin{aligned}
 & (A-z)Q(z)=1+K(z),\\
 & K(z)=\ii(\alpha\cdot\nabla\chi_0)R_0(z)(1-\chi_1)-\ii(\alpha\cdot\nabla\chi_2)(A-z_0)^{-1}\chi_1
 +(z_0-z)\chi_2(A-z_0)^{-1}\chi_1 .
\end{aligned}
\end{equation}
 % -------------- %
Indeed, apply $Q(z)$ to a $g\in L^2(U)$. The function $h=(1-\chi_1)g$ vanishes near $\overline{B_{R_0}}$ and extends by zero to an element of $L^2(\mathbb R^d)$. Put $w=R_0(z)h\in H^1(\mathbb R^d)$ so that $(D_m-z)w=h$; then $(1-\chi_0)w\in H^1(\mathbb R^d)$ is supported in $\{x:|x|>R_0\}$, by (B2) it lies in $\operatorname{dom}A$ and $A$ acts on it as $D_m$. By Leibnitz rule, $D_m(\varphi w)=\varphi D_mw-\mathrm i(\alpha\cdot\nabla\varphi)w$, we can rewrite $(A-z)(1-\chi_0)w$ as $(1-\chi_0)(1-\chi_1)g+\mathrm i(\alpha\cdot\nabla\chi_0)R_0(z)(1-\chi_1)g$, and using the first of the identities, we get
 % -------------- %
$$
(A-z)Q_1(z)g=(1-\chi_1)g+\mathrm i(\alpha\cdot\nabla\chi_0)R_0(z)(1-\chi_1)g .
$$
 % -------------- %
As for the interior term, put $u=(A-z_0)^{-1}\chi_1g\in\operatorname{dom}A$ so that $Au=z_0u+\chi_1g$. Since $\chi_2$ equals one near $\operatorname{supp}\chi_1\supset\overline{B_{R_0}}$, property (B1) applies: $\chi_2u\in\operatorname{dom}A$ and $A(\chi_2u)=\chi_2Au-\mathrm i(\alpha\cdot\nabla\chi_2)u$. Subtracting $z\chi_2u$ and using the second one of the mentioned identities, we obtain
 % -------------- %
$$
(A-z)Q_2g=\chi_1g+(z_0-z)\chi_2(A-z_0)^{-1}\chi_1g-\mathrm i(\alpha\cdot\nabla\chi_2)(A-z_0)^{-1}\chi_1g;
$$
 % -------------- %
summing the two expressions using $(1-\chi_1)g+\chi_1g=g$, we arrive at \eqref{Q(z)}.

Let $\chi\in C_c^\infty$ equal one near $\supp\chi_2$. Since $\chi_1$ and $\nabla\chi_0$ vanish there, we have $(1-\chi)K(z)=0$, hence $1+K=(1+K(1-\chi))(1+K\chi)$ and $(1+K(1-\chi))^{-1}=1-K(1-\chi)$. The family $K(\cdot)\chi$ is compact on $L^2(U)$ by Rellich theorem and (B3), and holomorphic on $\cD$, and satisfies
$\|K(\ii y)\chi\|\le C/y<1$ for large $y$ because $\|R_0(\ii y)\|,\|(A-\ii y)^{-1}\|\le1/y$, and the third term in \eqref{Q(z)} vanishes at $z=z_0$. By the analytic Fredholm theorem the family  $(1+K(\cdot)\chi)^{-1}$ is meromorphic on $\cD$ with finite-rank poles, and for $g$ supported where $\chi=1$ and $\im z>0$, $(A-z)^{-1}g=Q(z)(1+K(z)\chi)^{-1}g=:R(z)g$. Since $h=(1+K\chi)^{-1}g$ satisfies $h=g-K\chi h$, it is supported in the fixed compact set $\supp g\cup\supp\chi_2$, so
$Q(z)h$ makes sense for all $z\in\cD$ and the right-hand side is meromorphic on $\cD$ with values in $\dom_{\rm loc}A$, because one can always choose $\chi$ equal to one on any given compact set. Finally, for $\im z>0$ we have $w=(1-\chi_0)R(z)g\in H^1(\R^d)$ and $(D_m-z)w=(1-\chi_0)g+\ii(\alpha\cdot\nabla\chi_0)R(z)g$ by (B1), so $w$ equals the right-hand side of \eqref{ext}, and both sides can be continued meromorphically.
\end{proof}
 % -------------- %
\begin{definition}
The poles in of $R(\cdot)$ in $\cD$ are the \emph{resonances} of $A$ (in $\cD$). This includes the cases when $\im z>0$, or $\im z<0$ with $|\re z|<|m|$, when they are (real) eigenvalues of $A$.
\end{definition}
 % -------------- %

 % -------------- %
\begin{lemma}\label{lem:resstate}
If $z_*\in\cD$ is a pole of $R(\cdot)$, then there is a nonzero and $z_*$-outgoing $v\in\dom_{\rm loc}A$ such that $(A-z_*)v=0$.
\end{lemma}
 % -------------- %
\begin{proof}
Write $R(z)g=\sum_{j\ge-N}(z-z_*)^jA_jg$ with $N\ge1$ and $A_{-N}\ne0$, and choose $g$ from the range of the senior residue, $v:=A_{-N}g\neq0$. Comparing the coefficients of $(z-z_*)^{-N}$ in $(A-z)R(z)g=g$, applied after multiplication by a cut-off, using (B1) and the closedness of $A$ gives $(A-z_*)v=0$. At the right-hand side of \eqref{ext}, the factor $R_0(z)$ is holomorphic at $z_*$ and the bracket has a pole of order $N$ with leading coefficient $\ii(\alpha\cdot\nabla\chi_0)v$; comparing the leading coefficients, we get $(1-\chi_0)v=R_0(z_*)[\ii(\alpha\cdot\nabla\chi_0)v]$, hence $v$ is outgoing.
\end{proof}

%%%%%%%%%%%%%%%%%%%%%%%%%%%%%%%%
\subsection{Flux and uniqueness}

\begin{lemma}\label{lem:rellich}
Let $E\in\R$ with $|E|>|m|$, $k=k(E)$, and let $v\in H^1_{\rm loc}(\overline{\Om})$ be $E$-outgoing with $(D_m-E)v=0$ in $\Om$. Then
$v(x)=\ee^{\ii k|x|}|x|^{-(d-1)/2}\big(a(\hat x)+\cO(|x|^{-1})\big)$ with $a\in C^\infty(S^{d-1};\C^n)$ satisfying $(k\,\alpha\cdot\omega+m\beta-E)a(\omega)=0$, and
 % -------------- %
\begin{equation}\label{flux}
 \Phi(v):=\ipG{J\tr_-v}{\tr_-v}=\frac kE\int_{S^{d-1}}|a(\omega)|^2\dd\omega\ \ge0 .
\end{equation}
 % -------------- %
In particular, $\Phi(v)=0$ implies $v=0$.
\end{lemma}
 % -------------- %
\begin{proof}
For $|x|>R_1$, we have $v=(D_m+E)w$ with $w=G_k\ast h$ and $h\in\Lc$. The classical expansion \cite[\S2.2, \S3.4]{CK} gives $w=\ee^{\ii k|x|}|x|^{-(d-1)/2}(b(\hat x)+\cO(|x|^{-1}))$, $\nabla w=\ii k\hat xw+\cO(|x|^{-(d+1)/2})$, for real $k\ne0$ of either sign, hence the expansion of $v$ with $a=(k\alpha\cdot\omega+m\beta+E)b$ and
$(k\alpha\cdot\omega+m\beta-E)a=(k^2+m^2-E^2)b=0$. Green's formula \eqref{green} in $\Om\cap B_r$ at real $E$ gives $\ipG{Jv}{v}=\int_{|x|=r}\ip{(\alpha\cdot\hat x)v}{v}\,\dd S \to\int\ip{\alpha\cdot\omega\,a}{a}\,\dd\omega$. From $Ea=(k\alpha\cdot\omega+m\beta)a$, $E\ip{\alpha\cdot\omega a}{a} =k|a|^2+m\ip{\alpha\cdot\omega\beta a}{a}$; the left-hand side is real and $\alpha\cdot\omega\beta$ is anti-Hermitian, so $\ip{\alpha\cdot\omega a}{a} =\frac kE|a|^2$, which is \eqref{flux}, and $k/E>0$. If $\Phi(v)=0$ then $a=0$, $\int_{|x|=r}|v|^2\dd S=\cO(r^{-2})$, and since every component
solves $(\Delta+k^2)v_j=0$ for $|x|>R_1$, Rellich's theorem \cite[Lemma~2.12]{CK}
gives $v=0$ there. As $(\Delta+k^2)v=0$ in the connected set $\Om$, $v$ is real
analytic and vanishes identically.
\end{proof}
 % -------------- %

 % -------------- %
\begin{corollary}\label{cor:noext}
Under Assumption~\ref{hyp}, the exterior bag operator $T_-$ has no resonance (and no eigenvalue) at real $E$, $|E|>|m|$.
\end{corollary}
 % -------------- %
\begin{proof}
By Lemma~\ref{lem:resstate}, such a pole would give an outgoing solution $v\ne0$ with $P_+v=0$ on $\Gamma$; then $\Phi(v)=\ipG{JP_-v}{P_-v}=0$ must hold by \eqref{iso}, contradicting Lemma~\ref{lem:rellich}.
\end{proof}
 % -------------- %

\noindent For the MIT bag in $d=3$ this is the Rellich-type result of Dumant \cite[Thm.~7]{Dum1}.

%%%%%%%%%%%%%%%%%%%%%%%%%%%%%%%%%%%%%%%%%%%%%%%%%
\section{Boundary maps and the resolvent formula}
\label{sec:bmaps}

We introduce $\cG_\pm:=P_\pm H^{1/2}(\Gamma;\C^n)$, closed complementary subspaces of $H^{1/2}(\Gamma;\C^n)$, and let $\mathcal E_\pm:H^{1/2}(\Gamma)\to H^1(\Omega_\pm)$ be (non-unique) bounded right inverses of the traces $\tr_\pm$, assuming that the $\mathcal E_-$ have values supported in a fixed
ball. Recall that we defined $R_\pm(z):=(T_\pm-z)^{-1}$.
 % -------------- %
\begin{lemma}\label{lem:poisson}
Under Assumption~\ref{hyp}, we can make the following claims: \textup{(i)} For $z\in\rho(T_+)$ and $\varphi\in\cG_-$ there is a unique $u\in H^1(\Op)$ with $(D_m-z)u=0$, $P_-\tr_+u=\varphi$, namely $u=K_+(z)\varphi:=\mathcal E_+\varphi-R_+(z)(D_m-z)\mathcal E_+\varphi$. \textup{(ii)} Likewise, for $z\in\rho(T_-)$ and $\psi\in\cG_+$ there is a unique $v\in H^1(\Om)$ with $(D_m-z)v=0$, $P_+\tr_-v=\psi$, namely $v=K_-(z)\psi:=\mathcal E_-\psi-R_-(z)(D_m-z)\mathcal E_-\psi$. \textup{(iii)} $K_+$ is meromorphic on $\C$ with poles in $\sigma(T_+)$, and $K_-$ is analytically continued from $\{z:\im z>0\}$ to a meromorphic family $\cG_+\to H^1_{\rm loc}(\overline{\Om})$ on $\cD$ whose poles are resonances of $T_-$; $K_-(z)\psi$ is $z$-outgoing; and $K_-$ is holomorphic near every real $E$ with $|E|>|m|$.
\end{lemma}
 % -------------- %
\begin{proof}
(i) Let $u\in H^1(\Op)$ satisfy $(D_m-z)u=0$ and $P_-\tr_+u=\varphi$. Then $w:=u-\mathcal E_+\varphi$ satisfies $P_-\tr_+w=\varphi-P_-\varphi=0$, i.e.\ $w\in\dom T_+$, and $(T_+-z)w=-(D_m-z)\mathcal E_+\varphi$. Since $z\in\rho(T_+)$, this is equivalent to $w=-R_+(z)(D_m-z)\mathcal E_+\varphi$, that is, $u=K_+(z)\varphi$. Conversely, $K_+(z)\varphi$ belongs to $H^1(\Op)$, solves the equation, and $P_-\tr_+K_+(z)\varphi=P_-\varphi=\varphi$ because $R_+(z)$ maps into $\dom T_+$. (ii) is identical. (iii) follows from the obtained formul{\ae}, Proposition~\ref{prop:bb} applied to $T_-$, noting that the source $(D_m-z)\mathcal E_-\psi$ is compactly supported, and that \eqref{ext} shows that $R_-(z)g$ is outgoing, together with Corollary~\ref{cor:noext}.
\end{proof}
 % -------------- %

 % -------------- %
\begin{definition} \label{def:bmaps}
$\cA_+(z):=P_+\tr_+K_+(z)\in\mathcal B(\cG_-,\cG_+)$ and
$\cA_-(z):=P_-\tr_-K_-(z)\in\mathcal B(\cG_+,\cG_-)$, with the continuations of
Lemma~\ref{lem:poisson}(iii).
\end{definition}
 % -------------- %
\noindent These maps of the two bags can be called Poincar\'e--Steklov; for the MIT bag in $d=3$ see \cite{BBZ}. They are in a sense analogous to the Dirichlet-to-Neumann map, sending the prescribed half of the trace to the complementary half. In boundary-triple language $K_\pm(z)$ is the $\gamma$-field, and $\mathcal A_\pm(z) =P_\pm\gamma_\pm K_\pm(z)$ is the Weyl function. By construction, we have $\tr_+K_+(z)\varphi=\varphi+\cA_+(z)\varphi$ and $\tr_-K_-(z)\psi=\psi+\cA_-(z)\psi$.

 % -------------- %
\begin{lemma}\label{lem:pole}
Let $E$ be a simple eigenvalue of $T_+$, with the eigenfunction $u_E$ normalized and the trace $\psi_E=\tr_+u_E\in\cG_+$. Then $\psi_E\neq0$ and
 % -------------- %
$$
 K_+(z)=\frac{-\ii}{z-E}\,\ipG{\,\cdot\,}{J\psi_E}\,u_E+K_+^{\rm reg}(z),\quad
 \cA_+(z)=\frac{-\ii}{z-E}\,\ipG{\,\cdot\,}{J\psi_E}\,\psi_E+\cA_+^{\rm reg}(z),
$$
 % -------------- %
holds near $E$, with $K_+^{\rm reg}$, $\cA_+^{\rm reg}$ holomorphic near $E$.
\end{lemma}
 % -------------- %
\begin{proof}
Up  to a locally holomorhic `remainder', we have $R_+(z)=(E-z)^{-1}\ip{\cdot}{u_E}u_E$. Denoting $w=\mathcal E_+\varphi$, and using $\tr_+w=\varphi$, we get  $\ip{(D_m-z)w}{u_E}=(E-z)\ip w{u_E}-\ii\ipG{J\varphi}{\psi_E}$ from \eqref{green} (in which we changed notation, $u\to w$ and $w\to u_E$). Inserting into $K_+(z)\varphi=\mathcal E_+\varphi-R_+(z)(D_m-z)\mathcal E_+\varphi$ with the above $R_+(z)$ we get, up to a locally holomorphic remainder,
 % -------------- %
$$
K_+(z)\varphi=\underbrace{\mathcal E_+\varphi-\langle\mathcal E_+\varphi,u_E\rangle u_E}_{\text{holomorphic}}+\frac{\mathrm i}{E-z}\langle J\varphi,\psi_E\rangle_\Gamma\,u_E+\cdots =\frac{-\mathrm i}{z-E}\langle\varphi,J\psi_E\rangle_\Gamma\,u_E+\cdots\,;
$$
 % -------------- %
in the last step we moved $J$ in the residue across the pairing, $\ipG{J\varphi}{\psi_E}=\ipG{\varphi}{J\psi_E}$. If $\psi_E=0$, then $\tr_+u_E=0$ and the extension of $u_E$ by zero solves $(D_m-E)u=0$ in $\R^d$, is real analytic and compactly supported, hence zero. Finally, using $P_-\psi_E=0$, equivalent to $P_+\psi_E=\psi_E$, we get the expression of $\cA_+(z)$.
\end{proof}

\begin{proposition}[Krein-type formula]\label{prop:krein}
Adopt Assumption~\ref{hyp}. Let $z\in\rho(T_+)\cap\rho(T_-)$ and suppose that $\Theta(z):=1-\theta^2\cA_-(z)\cA_+(z)$ is invertible in $\mathcal B(\cG_-)$. Then
$H_\theta-z:\dom H_\theta\to L^2$ is bijective and for $g=g_+\oplus g_-\in L^2(\R^d;\C^n)$ we have
 % -------------- %
\begin{equation}\label{krein}
\begin{aligned}
 (H_\theta-z)^{-1}g&=R_{\rm d}(z)g+\theta\,C(z)\Theta(z)^{-1}L(z)g
 +\theta\big(0\oplus K_-(z)\tr_+R_+(z)g_+\big),\\
 C(z)\varphi&:=K_+(z)\varphi\oplus\theta K_-(z)\cA_+(z)\varphi,\\
 L(z)g&:=\tr_-R_-(z)g_-+\theta\cA_-(z)\tr_+R_+(z)g_+ ,
\end{aligned}
\end{equation}
 % -------------- %
where $R_{\rm d}:=R_+\oplus R_-$ is the decoupled resolvent. In particular $H_\theta$ is self-adjoint for $|\theta|<\theta_1:= \min_\pm\big(\|\cA_-(\pm\ii)\|\,\|\cA_+(\pm\ii)\|\big)^{-1/2}$ and $(H_\theta-z)^{-1}$ is bounded from $L^2$ to $H^1(\Omega_+)\oplus H^1(\Omega_-)$
\end{proposition}
\begin{proof}
We consider a fixed $z$ and do not indicate it in the following. First we get boundary data of the decoupled resolvent, $r_\pm=P_\pm r_\pm\in\cG_+$ for a given $g$.
Since $R_\pm g_\pm\in\dom T_\pm\subset H^1(\Omega_\pm)$, both traces belong to $H^{1/2}(\Gamma;\C^n)$, and the boundary conditions $P_\mp\tr_\pm R_\pm g_\pm=0$ mean that $r_\pm=P_\pm r_\pm\in\cG_\pm$. Moreover, $g_\pm\mapsto r_\pm$ are bounded from $L^2(\Omega_\pm)$ to $H^{1/2}(\Gamma)$, because $R_\pm$ are bounded from $L^2$ to $H^1$. Next, for $\varphi\in\cG_-$ and $\psi\in\cG_+$ we make the following Ansatz
 % -------------- %
\begin{equation}\label{Ansatz}
 f_+:=R_+g_++K_+\varphi,\qquad f_-:=R_-g_-+K_-\psi .
\end{equation}
 % -------------- %
By Lemma~\ref{lem:poisson}, we have $f_\pm\in H^1(\Omega_\pm)$ and $(D_m-z)f_\pm=g_\pm$ holds for any choice of $\varphi,\psi$. Using $\tr_+K_+\varphi=\varphi +\cA_+\varphi$ and $\tr_-K_-\psi=\psi+\cA_-\psi$ with $\cA_+\varphi\in\cG_+$, $\cA_-\psi\in\cG_-$, we can write each $\tr_\pm f_\pm$ as a sum of parts in $\cG_\pm$, specifically
 % -------------- %
\begin{equation}\label{comps}
 P_-f_+=\varphi,\;\; P_+f_+=r_++\cA_+\varphi,\quad\;
 P_+f_-=\psi,\;\; P_-f_-=r_-+\cA_-\psi .
\end{equation}
 % -------------- %
In view of \eqref{comps}, the function $f=f_+\oplus f_-$ obeys the transmission condition \eqref{tctheta} if and only if
 % -------------- %
\begin{equation}\label{system}
 \varphi=\theta\,(r_-+\cA_-\psi),\qquad \psi=\theta\,(r_++\cA_+\varphi).
\end{equation}
 % -------------- %
Inserting the second equation into the first one, we find $\varphi=\theta r_-+\theta^2\cA_-r_++\theta^2\cA_-\cA_+\varphi$, i.e.
 % -------------- %
\begin{equation}\label{reduced}
 \Theta\,\varphi=\theta\,\big(r_-+\theta\cA_-r_+\big)=\theta\,Lg ,
\end{equation}
 % -------------- %
where $Lg\in\cG_-$. Conversely, if $\varphi$ solves \eqref{reduced} and $\psi$ is \emph{defined} by the second equation in \eqref{system}, then the first one holds as well. Hence \eqref{system} is equivalent to \eqref{reduced} together with $\psi=\theta(r_++\cA_+\varphi)$. By assumption, $\Theta$ is invertible in $\mathcal B(\cG_-)$, hence we may set
 % -------------- %
$$
 \varphi:=\theta\,\Theta^{-1}Lg\in\cG_-,\quad
 \psi:=\theta\,(r_++\cA_+\varphi)\in\cG_+ .
$$
 % -------------- %
As we have akready demonstrated, the function $f$ given by \eqref{Ansatz} satisfies $f_\pm\in H^1(\Omega_\pm)$ and \eqref{tctheta}, so that $f\in\dom H_\theta$,
and $(H_\theta-z)f=g$; thus $H_\theta-z$ is surjective. Furthermore,
 % -------------- %
\begin{align*}
 f&=R_{\rm d}g+K_+\varphi\oplus K_-\psi
 =R_{\rm d}g+\big(K_+\varphi\oplus\theta K_-\cA_+\varphi\big)
 +\theta\,\big(0\oplus K_-r_+\big)\\
 &=R_{\rm d}g+C\varphi+\theta\,\big(0\oplus K_-\tr_+R_+g_+\big)
 =R_{\rm d}g+\theta\,C\,\Theta^{-1}Lg+\theta\,\big(0\oplus K_-\tr_+R_+g_+\big),
\end{align*}
 % -------------- %
which is the right-hand side of \eqref{krein}. All the operators involved are bounded as maps between the respective spaces: $R_\pm:L^2\to H^1$,
$\tr_\pm:H^1\to H^{1/2}$, $K_\pm:\cG_\mp\to H^1(\Omega_\pm)$, $\cA_\pm:\cG_\mp\to\cG_\pm$, and $\Theta^{-1}$ on $\cG_-$. Consequently, $g\mapsto f$ is bounded from $L^2(\R^d)$ to $H^1(\Op)\oplus H^1(\Om)$.

Next we have to check the map is also injective. Let $f\in\dom H_\theta$ satisfy $(H_\theta-z)f=0$, and put $\varphi:=P_-\tr_+f_+\in\cG_-$, $\psi:=P_+\tr_-f_-\in\cG_+$. Then $f_+\in H^1(\Op)$ solves $(D_m-z)f_+=0$ with $P_-\tr_+f_+=\varphi$, hence $f_+=K_+\varphi$ by the uniqueness part of Lemma~\ref{lem:poisson}(i); in the same way, $f_-=K_-\psi$. Comparing with \eqref{Ansatz}, we get $r_\pm=0$, and consequently, \eqref{system},
\eqref{reduced} give $\Theta\varphi=0$ and $\psi=\theta\cA_+\varphi$. Since $\Theta$ is injective by assumption, $\varphi=0$, then $\psi=0$, and $f=0$.
Taken together, we have shown that $H_\theta-z$ is a bijection of $\dom H_\theta$ onto $L^2$ with the inverse~\eqref{krein}.

It remains to check the self-adjointness for small $|\theta|$. The operator $H_\theta$ is densely defined, its domain contains $C_c^\infty(\R^d\setminus\Gamma;\C^n)$, and the symmetry follows from Lemma~\ref{lem:sym}(i). Under Assumption~\ref{hyp}, the points $\pm\ii$ belong to $\rho(T_+)\cap\rho(T_-)$. Requiring thus $|\theta|<\theta_1$, we get
 % -------------- %
$$
 \big\|\theta^2\cA_-(\pm\ii)\cA_+(\pm\ii)\big\|_{\mathcal B(\cG_-)}
 \le\theta^2\,\|\cA_-(\pm\ii)\|\,\|\cA_+(\pm\ii)\|<1,
$$
 % -------------- %
so that $\Theta(\pm\ii)$ are invertible by means of the Neumann series. By the already established surjectivity, $\ran(H_\theta\mp\ii)=L^2(\R^d;\C^n)$, hence the basic self-adjointness criterion applies.
\end{proof}

In the cases (a)--(c) of Remark~\ref{rem:hyp} self-adjointness of $H_\theta$ is known for all $\theta\in(-1,1)$ \cite{BEHL2,BHOP,BHSS,CLMT}; for $\lambda=0$ it suffices to know it at one point of each hyperbola, by \cite[Cor.~3.2]{DP}. Note also that $(H_\theta-z)^{-1}g-R_{\rm d}(z)g =\theta\,\big(K_+\tr_-R_-g_-\oplus K_-\tr_+R_+g_+\big)+\cO(\theta^2)$ so that the resolvent perturbation  is \emph{off-diagonal} in $L^2(\Op)\oplus L^2(\Om)$ to the first order in $\theta$.

\begin{proof}[Proof of Theorem~\ref{thm:noemb}]
Let $E$ be real, $|E|>|m|$, and suppose that it is a pole of the continued resolvent of $H_\theta$ (in our convention, this includes eigenvalues). By Lemma~\ref{lem:resstate} there is $f\ne0$, belonging locally to $\dom H_\theta$, with $(D_m-E)f_\pm=0$, satisfying \eqref{tctheta}, and $f_-$
outgoing. The argument in the proof of Lemma~\ref{lem:sym}(i) yields $\ipG{Jf_-}{f_-}=\ipG{Jf_+}{f_+}$, and Green's formula \eqref{green} in $\Op$ at real $E$ gives
$\ipG{Jf_+}{f_+}=0$. By Lemma~\ref{lem:rellich}, we then get $f_-=0$, and the transmission condition \eqref{tctheta} implies $P_-f_+=0$. Since $\theta\ne0$, this means $P_+f_+=0$ so that $\tr_+f_+=0$ and $f_+=0$ as in the proof of Lemma~\ref{lem:pole}, which is a contradiction.
\end{proof}

%%%%%%%%%%%%%%%%%%%%%%%%%%%%%%%%%%%%%%%%%%%%%%%%%%%%%%%%%%%
\section{Proof of the pole expansion and of the Fermi rule}
\label{sec:fermi}

Now we are ready to prove our main result. We will split the proof into two parts.

\begin{proof}[Proof of Theorem~\ref{thm:main}, poles of the resolvent]
We write $\psi=\psi_E$ and denote by
 % -------------- %
\begin{equation}\label{ell}
 \ell(\varphi):=\ipG{\varphi}{J\psi}=\ipG{J\varphi}{\psi},\qquad \varphi\in\cG_-,
\end{equation}
 % -------------- %
the bounded linear functional on $\cG_-$ appearing in Lemma~\ref{lem:pole}. The spectrum of $T_+$ is discrete, the resonances of $T_-$ form a discrete subset of $\cD$, and $E$ is not one of them by Corollary~\ref{cor:noext}. Hence there is $\varrho_0>0$ such that the closed disc of radius $2\varrho_0$ centred at $E$ lies in $\cD$, contains no point of $\sigma(T_+)$ other than $E$, and no resonance of $T_-$; we put $\cU:=\{z:|z-E|<\varrho_0\}$ and $\cU':=\{z:|z-E|<2\varrho_0\}$. Fix a function $\varrho\in C_c^\infty(\R^d)$ with $\varrho=1$ near $\overline\Omega$. By Proposition~\ref{prop:bb} applied to $T_-$ and by Lemma~\ref{lem:poisson}(iii), the families $\tr_-R_-(z)\varrho$, $K_-(z)$ and $\cA_-(z)$ are holomorphic on a neighbourhood of $\overline{\cU'}$, and by Lemma~\ref{lem:pole} the same is true for $K_+^{\rm reg}$ and $\cA_+^{\rm reg}$, while $R_+$, $K_+$, $\cA_+$ are holomorphic on $\overline{\cU'}\setminus\{E\}$ with a simple pole at $E$. We introduce the costants
 % -------------- %
$$
 C_0:=\sup_{z\in\cU'}\|\cA_-(z)\cA_+^{\rm reg}(z)\|_{\mathcal B(\cG_-)},\qquad
 M_0:=\|\ell\|\,\sup_{z\in\cU'}\|\cA_-(z)\psi\|_{H^{1/2}(\Gamma)},
$$
 % -------------- %
and denote $s:=\theta^2$, and $s_0:=1/(2C_0)$, allowing in the following $s$ to be complex. For $|s|<s_0$ the operator
 % -------------- %
$$
 \Theta_r(z,s):=1-s\,\cA_-(z)\cA_+^{\rm reg}(z)
$$
 % -------------- %
is invertible by the Neumann-series with $\|\Theta_r(z,s)^{-1}\|\le2$, and $\Theta_r^{-1}$ is holomorphic in the region $(z,s)\in\cU'\times\{s:|s|<s_0\}$. Inserting
the decomposition of $\cA_+$ from Lemma~\ref{lem:pole} into $\Theta(z)=1-s\,\cA_-(z)\cA_+(z)$, we get for any $z\in\cU'\setminus\{E\}$ the expression
 % -------------- %
\begin{equation}\label{Theta-split}
 \Theta(z)=\Theta_r(z,s)+\frac{\ii s}{z-E}\;\ell(\,\cdot\,)\;\cA_-(z)\psi ,
\end{equation}
 % -------------- %
that is, a rank-one perturbation of an invertible operator.

This allows us to perform a \emph{scalar reduction}. We write \eqref{Theta-split} as $\Theta=\Theta_r\big(1+c\,\ell(\cdot)\,b\big)$ with $c=\ii s/(z-E)$ and $b=\Theta_r^{-1}\cA_-(z)\psi\in\cG_-$. The operator $1+c\,\ell(\cdot)b$ is invertible if and only if $1+c\,\ell(b)\neq0$, and then its inverse is $1-\frac{c}{1+c\,\ell(b)}\,\ell(\cdot)\,b$. Since
 % -------------- %
$$
 1+c\,\ell(b)=\frac{F(z,s)}{z-E}\quad\text{with}\;\;
 F(z,s):=z-E+\ii s\,g(z,s),\;\;
 g(z,s):=\ell\big(\Theta_r(z,s)^{-1}\cA_-(z)\psi\big),
$$
 % -------------- %
we conclude that for any $z\in\cU'\setminus\{E\}$ the operator $\Theta(z)$ is invertible in $\mathcal B(\cG_-)$ if and only if $F(z,s)\ne0$, in which case we have
 % -------------- %
\begin{equation}\label{SM}
 \Theta(z)^{-1}=\Theta_r^{-1}-\frac{\ii s}{F(z,s)}\;
 \ell\big(\Theta_r^{-1}\cdot\big)\;\Theta_r^{-1}\cA_-(z)\psi ,
\end{equation}
 % -------------- %
the second term being a rank-one operator in $\cG_-$. The function $F$ in the denominator is holomorphic on $\cU'\times\{s:|s|<s_0\}$, its only zero in $\mathcal U'$ is $z(s)$, and $|g(z,s)|\le2M_0$. Let further $s_1:=\min\{s_0,\varrho_0/(4M_0)\}$ and $|s|<s_1$. Then
 % -------------- %
$$
 |F(z,s)-(z-E)|=|sg(z,s)| \le 2M_0|s|<\tfrac12\varrho_0\le\tfrac12|z-E|
 \quad\text{for }z\in\cU'\setminus\cU,
$$
 % -------------- %
so that $|F(z,s)|\ge\frac12\varrho_0$ holds on $\cU'\setminus\cU$, in particular on $\partial\cU$. By Rouch\'e's theorem $F(\cdot,s)$ has exactly one zero $z(s)$ in $\cU$, which is simple, and there is no other zero in $\cU'$. The formula
 % -------------- %
$$
 z(s)=\frac1{2\pi\ii}\oint_{\partial\cU}z\,\frac{\partial_zF(z,s)}{F(z,s)}\,\dd z
$$
 % -------------- %
shows that $s\mapsto z(s)$ is holomorphic in $\{s:|s|<s_1\}$, and $z(0)=E$.

To find the expansion, note that by the Neumann series $\Theta_r^{-1}=1+s\,\cA_-\cA_+^{\rm reg}+\cO(s^2)$ uniformly on $\cU$, hence by the definition of $g(z,s)$ and
\eqref{ell} we get
 % -------------- %
$$
 g(z,s)=\ipG{J\cA_-(z)\psi}{\psi}
 +s\,\ipG{J\cA_-(z)\cA_+^{\rm reg}(z)\cA_-(z)\psi}{\psi}+\cO(s^2).
$$
 % -------------- %
With $G(z)=-\ii\ipG{J\cA_-(z)\psi}{\psi}$ as in \eqref{a2}, the equation $F(z,s)=0$ thus reads
 % -------------- %
\begin{equation}\label{zexp}
 z-E=s\,G(z)-\ii s^2\,\ipG{J\cA_-(z)\cA_+^{\rm reg}(z)\cA_-(z)\psi}{\psi}+\cO(s^3).
\end{equation}
 % -------------- %
In particular, $z(s)-E=sG(E)+\cO(s^2)$, hence $G(z(s))=G(E)+s\,G'(E)G(E)+\cO(s^2)$, and substituting this back into \eqref{zexp}, we obtain
 % -------------- %
$$
 z(s)=E+s\,G(E)+s^2\Big(G'(E)G(E)
 -\ii\,\ipG{J\cA_-(E)\cA_+^{\rm reg}(E)\cA_-(E)\psi}{\psi}\Big)+\cO(s^3),
$$
 % -------------- %
which gives \eqref{a2} and \eqref{a4} expressed in terms of $s=\theta^2$.

Next we have to check the sign of the leading term of the imaginary part, $\im a_2<0$. Denote $v_E:=K_-(E)\psi$, then by Lemma~\ref{lem:poisson}(iii), $v_E\in H^1_{\rm loc}(\overline{\Om})$ is $E$-outgoing, $(D_m-E)v_E=0$ in $\Om$, and $\tr_-v_E=\psi+\cA_-(E)\psi$ with $\psi\in\cG_+$, $\cA_-(E)\psi\in\cG_-$. It
is the only outgoing solution with $P_+\tr_-v=\psi$, because the difference $v$ of two such solutions is outgoing with $P_+\tr_-v=0$, so $\Phi(v)=0$ holds by \eqref{iso}, and $v=0$ by Lemma~\ref{lem:rellich}. Expanding the quadratic form \eqref{flux} and using \eqref{iso} for both diagonal terms, we get
 % -------------- %
$$ %\begin{equation}\label{Phi-cross}
 \Phi(v_E)=\ipG{J\cA_-(E)\psi}{\psi}+\ipG{J\psi}{\cA_-(E)\psi}
 =2\re\ipG{J\cA_-(E)\psi}{\psi}=-2\im a_2 ,
$$ %\end{equation}
 % -------------- %
because the two terms are mutually complex conjugate, $J$ is Hermitian, and as we pointed up above, $a_2=-\ii\ipG{J\cA_-(E)\psi}{\psi}$. Since
$P_+\tr_-v_E=\psi\neq0$ by Lemma~\ref{lem:pole}, we have $v_E\ne0$, and Lemma~\ref{lem:rellich} yields $\Phi(v_E)=\frac kE\|a_E\|^2_{L^2(S^{d-1})}>0$, which is \eqref{width}. Consequently $a_2\ne0$ and, after making $s_1$ smaller if necessary,
 % -------------- %
$$
 z(s)\neq E\ \text{ for }0<|s|<s_1,\quad \im z(s)<0\ \text{ for }0<s<s_1 .
$$
 % -------------- %
Note that $F(E,s)=\ii s\,g(E,s)\ne0$ for all such $s$, so that the right-hand side of the relation \eqref{SM} is holomorphic also at $z=E$.

Let us further check that the solution we found is indeed associated with a pole of the continued resolvent. Consider $0<|\theta|<\theta_0:= \min\{\theta_1,\sqrt{s_1}\}$ with $\theta$ real, and $s=\theta^2$. By Proposition~\ref{prop:krein} the operator $H_\theta$ is self-adjoint and $(H_\theta\mp\ii)^{-1}$ maps $L^2$ boundedly into $H^1(\Op)\oplus H^1(\Om)$, hence (B1)--(B3) hold and Proposition~\ref{prop:bb} applies to $A=H_\theta$.

Let first $z\in\cU'$ with $\im z>0$. Then $z\in\rho(T_+)\cap\rho(T_-)$, and $F(z,s)\ne0$ because the only zero of $F(\cdot,s)$ in $\cU'$ lies in the
lower complex halfplane. Thus $\Theta(z)$ is invertible, and Krein's formula \eqref{krein} holds with $\Theta(z)^{-1}$ given by \eqref{SM},
 % -------------- %
\begin{equation}\label{contour}
 \varrho(H_\theta-z)^{-1}\varrho=\varrho R_{\rm d}(z)\varrho
 +\theta\,\varrho\,C(z)\,\Theta(z)^{-1}L(z)\varrho
 +\theta\,\varrho\big(0\oplus K_-(z)\tr_+R_+(z)\big)\varrho .
\end{equation}
 % -------------- %
As argued at the beginning of the proof, every factor on the right-hand side is meromorphic on $\cU'$: the families $\varrho R_-\varrho$, $\tr_-R_-\varrho$, $K_-$,
$\cA_-$, $\Theta_r^{-1}$ are holomorphic, $R_+$, $K_+$, $\cA_+$ have a pole at $E$ only, and finally, $1/F$ has a pole at $z(s)$ only. Since $\cU'$ is connected,
the right-hand side of \eqref{contour} coincides on $\cU'$ with the meromorphic continuation of $\varrho(H_\theta-z)^{-1}\varrho$ given by Proposition~\ref{prop:bb}, and its poles in $\cU'$ are contained in $\{E,z(s)\}$. As for the two possible poles, $E$ is not a pole by Theorem~\ref{thm:noemb} because $\theta\ne0$ and $H_\theta$ is self-adjoint.

On the other hand, since the point $z(s)\ne E$, all the factors in \eqref{contour} except $\Theta^{-1}$ are holomorphic at it. By \eqref{SM}, $\Theta^{-1}$ has there at most a simple pole with the residue
 % -------------- %
$$
 -\frac{\ii s}{\partial_zF(z(s),s)}\;
 \ell\big(\Theta_r^{-1}\,\cdot\,\big)\;\Theta_r^{-1}\cA_-\psi\,\Big|_{z=z(s)},
$$
 % -------------- %
which has rank one. Hence $\varrho(H_\theta-z)^{-1}\varrho$ has at $z(s)$ at most a simple pole, with the residue of rank $\le1$. As the mollifier $\varrho$ can be chosen equal to one on an arbitrarily large ball, the same is true for the family $R(z)$ of Proposition~\ref{prop:bb}. To finish this part of the argument, we must check that the residue \emph{does not vanish.} We have shown that $|F(z,s)|\ge\frac12\varrho_0$ holds on $\cU'\setminus\cU$, in particular, it holds on  $\partial\cU$, hence $\|\Theta(z)^{-1}\|\le 2+16M_0|s|/\varrho_0\le6$ by \eqref{SM}. Moreover, the operators $\varrho C(z)$, $L(z)\varrho$, $\varrho(0\oplus K_-(z)\tr_+R_+(z))\varrho$ are bounded uniformly in $z\in\partial\cU$ and $|\theta|<1$, being holomorphic
near $\partial\cU$ and polynomial in $\theta$. By \eqref{contour}, we then have
 % -------------- %
$$
 \sup_{z\in\partial\cU}\big\|\varrho(H_\theta-z)^{-1}\varrho
 -\varrho R_{\rm d}(z)\varrho\big\|=\cO(\theta)\quad\text{as}\;\; \theta\to0 .
$$
 % -------------- %
On the other hand, $R_+(z)=(E-z)^{-1}\ip{\cdot}{u_E}u_E$, up to a locally holomorphic remainder, and $\varrho R_-\varrho$ is holomorphic in $\cU'$, so
 % -------------- %
$$
 \oint_{\partial\cU}\varrho R_{\rm d}(z)\varrho\,\dd z
 =-2\pi\ii\,\big(\ip{\cdot}{u_E}u_E\oplus0\big)\neq0 ,
$$
 % -------------- %
where we used the fact that $\varrho=1$ on $\Op$. Therefore, after choosing $\theta_0$ smaller if needed, $\oint_{\partial\cU}\varrho(H_\theta-z)^{-1}\varrho\,\dd z\ne0$ for $0<|\theta|<\theta_0$, so $\varrho(H_\theta-z)^{-1}\varrho$ has a true pole in $\cU$, which must be~$z(s)$. Summing up this part, for $0<|\theta|<\theta_0$ the point $z(s)$, which we write with an abuse of notation as $z(\theta)$, is the only resonance of $H_\theta$ in $\cU$; it is a simple pole with a rank-one residue, and it depends holomorphically on $\theta^2$.
\end{proof}

\begin{proof}[Proof of Theorem~\ref{thm:main}, formula \eqref{fgr} and the golden rule]
Let $E$ and $k=k(E)$ be as above; recall that $k\in\R\setminus\{0\}$ by assumption and without loss of generality we may suppose that $kE>0$. For $\omega\in S^{d-1}$ the Hermitian matrix $k\,\alpha\cdot\omega+m\beta$ squares to $k^2+m^2=E^2$ and has zero trace, so $\ker(k\,\alpha\cdot\omega+m\beta-E)$ has dimension $n/2$. For $e$ in this space the plane wave
 % -------------- %
$$
 p_{\omega,e}(x):=\ee^{\ii k\omega\cdot x}e\quad\text{satisfies}\quad
 (D_m-E)p_{\omega,e}=(k\,\alpha\cdot\omega+m\beta-E)p_{\omega,e}=0 .
$$
 % -------------- %
Let us next note that the results of Sec.~3 remain valid, with the same proofs, if the upper half-plane is replaced by the lower one. This gives the continuation $R_0^{\rm in}(E)$ of $R_0(z)$ from $\{z:\im z<0\}$ to real $E$, with the kernel $(D_m+E)G_{-k}(x-y)$, the notion of an \emph{$E$-incoming} function, and the continuation $R_-^{\rm in}(z)$ of $(T_--z)^{-1}$ from $\{z:\im z<0\}$. In Lemma~\ref{lem:rellich}, $k$ is replaced by $-k$: an incoming solution $v$ of $(D_m-E)v=0$ in $\Om$ satisfies
 % -------------- %
\begin{equation}\label{inc-exp}
 v(x)=\ee^{-\ii k|x|}|x|^{-(d-1)/2}\big(b(\hat x)+\cO(|x|^{-1})\big),\quad
 (-k\,\alpha\cdot\omega'+m\beta-E)\,b(\omega')=0,
\end{equation}
 % -------------- %
moreover, $\Phi(v)=-\frac kE\|b\|^2\le0$, and $\Phi(v)=0$ implies $v=0$. As in Corollary~\ref{cor:noext}, $R_-^{\rm in}$ has no pole at real $E$ with $|E|>|m|$. This allows us to construct scattering solutions: with the same $\chi_0$ as in Proposition~\ref{prop:bb} we  define
 % -------------- %
$$
 w^-_{\omega,e}:=(1-\chi_0)\,p_{\omega,e}
 -R_-^{\rm in}(E)\big[\ii(\alpha\cdot\nabla\chi_0)\,p_{\omega,e}\big].
$$
 % -------------- %
The first term vanishes near $\Gamma$ and $(D_m-E)(1-\chi_0)p_{\omega,e}=\ii(\alpha\cdot\nabla\chi_0)p_{\omega,e}$, which is compactly supported; the second term belongs locally to $\dom T_-$ and $(T_--E)R_-^{\rm in}(E)h=h$. This implies
 % -------------- %
$$
 (D_m-E)\,w^-_{\omega,e}=0\ \text{ in }\Om,\quad
 P_+\tr_-w^-_{\omega,e}=0\ \text{ on }\Gamma ,
$$
 % -------------- %
and outside $\supp\chi_0$ the difference $w^-_{\omega,e}-p_{\omega,e}$ equals $-R_-^{\rm in}(E)[\ii(\alpha\cdot\nabla\chi_0)\,p_{\omega,e}]$, which is incoming by means of the analogy with \eqref{ext}; thus it has the expansion \eqref{inc-exp}. The function $w^-_{\omega,e}$ by construction does not depend on $\chi_0$: the difference of two such functions is an incoming solution with $P_+\tr_-(\cdot)=0$, hence it vanishes.

Let us turn to formula \eqref{fgr}; fix $\omega$ and $e$, and write for brevity $v=v_E$, $a=a_E$, $w=w^-_{\omega,e}$, and  $p=p_{\omega,e}$. First we use Green's formula again, choosing $r$ to be so large that $\overline\Omega\subset B_r$; the domain $\Om\cap B_r$ has the outer normal $-\nu$ on $\Gamma$ and $\hat x$ on the sphere, and both $v$ and $w$ solve there $(D_m-E)u=0$ there with real $E$. Integrating by parts as in \eqref{green}, we get
 % -------------- %
$$
 0=\ip{D_mv}{w}_{\Om\cap B_r}-\ip{v}{D_mw}_{\Om\cap B_r}
 =\ii\,\ipG{J\tr_-v}{\tr_-w}-\ii\int_{|x|=r}\ip{(\alpha\cdot\hat x)v}{w}\,\dd S .
$$
 % -------------- %
On $\Gamma$ we have $\tr_-v=\psi+\cA_-(E)\psi$ and $\tr_-w\in\cG_-$, so the part with $\cA_-(E)\psi\in\cG_-$ in the first term on the right-hand side drops out by \eqref{iso}. Thus
 % -------------- %
\begin{equation}\label{green-ext}
 \ipG{J\psi_E}{w^-_{\omega,e}}=\int_{|x|=r}\ip{(\alpha\cdot\hat x)v}{w}\,\dd S
 \quad\text{for all large }r .
\end{equation}
 % -------------- %
Concerning the asymptotics, we use the expansion in powers of $|x|^{-1}$ with smooth coefficients \cite[\S2.2, \S3.4]{CK},
 % -------------- %
$$
 v(x)=\ee^{\ii kr}r^{-(d-1)/2}\big(a(\omega')+r^{-1}a_1(\omega')+\cO(r^{-2})\big),
 \qquad x=r\omega',
$$
 % -------------- %
uniformly in $\omega'\in S^{d-1}$, and split into $w=(w-p)+p$ in \eqref{green-ext}. Consider first the contribution of $w-p$: by \eqref{inc-exp} and $\dd S=r^{d-1}\dd\omega'$, we have
 % -------------- %
$$
 \int_{|x|=r}\ip{(\alpha\cdot\hat x)v}{w-p}\,\dd S
 =\ee^{2\ii kr}\int_{S^{d-1}}\ip{\alpha\cdot\omega'\,a(\omega')}{b(\omega')}\,\dd\omega'
 +\cO(r^{-1})
$$
 % -------------- %
with the integrand on the right-hand side vanishing identically. Indeed, if $(k\,\alpha\cdot\omega'+m\beta)a=Ea$ and $(-k\,\alpha\cdot\omega'+m\beta)b=Eb$, then
 % -------------- %
$$
 E\ip ab=\ip{(k\,\alpha\cdot\omega'+m\beta)a}{b},\quad
 E\ip ab=\ip{a}{(-k\,\alpha\cdot\omega'+m\beta)b},
$$
 % -------------- %
and subtracting the two we get $2k\ip{\alpha\cdot\omega'a}{b}=0$. As for the contribution of $p$, we have
 % -------------- %
$$
 \int_{|x|=r}\ip{(\alpha\cdot\hat x)v}{p}\,\dd S
 =r^{\frac{d-1}2}\ee^{\ii kr}\int_{S^{d-1}}
 \ip{\alpha\cdot\omega'\big(a+r^{-1}a_1\big)(\omega')}{e}\,
 \ee^{-\ii kr\,\omega'\cdot\omega}\,\dd\omega'+\cO\big(r^{\frac{d-5}2}\big).
$$
 % -------------- %
By the stationary phase formula on the sphere \cite[Sec.~VIII.3]{St}, for $h\in C^\infty(S^{d-1})$ we have
 % -------------- %
$$
 \int_{S^{d-1}}h(\omega')\,\ee^{-\ii kr\,\omega'\cdot\omega}\,\dd\omega'
 =\Big(\frac{2\pi}{|k|r}\Big)^{\frac{d-1}2}\Big(c_+\ee^{-\ii kr}h(\omega)
 +c_-\ee^{\ii kr}h(-\omega)\Big)+\cO\big(r^{-\frac{d+1}2}\big),
$$
 % -------------- %
where $c_\pm=\ee^{\pm\ii\pi(d-1)\operatorname{sgn}(k)/4}$. Hence the term with $a_1$ and all the remainders are $\cO(r^{-1})$, and with $h(\omega')=\ip{\alpha\cdot\omega'a(\omega')}{e}$ we obtain
 % -------------- %
$$
 \int_{|x|=r}\ip{(\alpha\cdot\hat x)v}{p}\,\dd S
 =\Big(\frac{2\pi}{|k|}\Big)^{\frac{d-1}2}\Big(c_+\,h(\omega)
 +c_-\ee^{2\ii kr}h(-\omega)\Big)+\cO(r^{-1}).
$$
 % -------------- %
At the right-hand side,  $h(-\omega)=-\ip{\alpha\cdot\omega\,a(-\omega)}{e}=0$ by an orthogonality argument analogous to  the one used above, because
$(-k\,\alpha\cdot\omega+m\beta)a(-\omega)=Ea(-\omega)$ and $(k\,\alpha\cdot\omega+m\beta)e=Ee$. At $\omega'=\omega$ both $a(\omega)$ and $e$ belong to $\ker(k\,\alpha\cdot\omega+m\beta-E)$, and
 % -------------- %
$$
 E\ip{\alpha\cdot\omega\,a}{e}
 =\ip{\alpha\cdot\omega\,(k\,\alpha\cdot\omega+m\beta)a}{e}
 =k\ip ae+m\ip{\alpha\cdot\omega\,\beta a}{e},
$$
 % -------------- %
$$
 E\ip{\alpha\cdot\omega\,a}{e}
 =\ip{\alpha\cdot\omega\,a}{(k\,\alpha\cdot\omega+m\beta)e}
 =k\ip ae-m\ip{\alpha\cdot\omega\,\beta a}{e},
$$
 % -------------- %
since  $\alpha$ and $\beta$ anticommute, so that $h(\omega)=\frac kE\ip{a(\omega)}{e}$. We have thus found that the left-hand side of \eqref{green-ext} does not depend on $r$, and letting $r\to\infty$ we get
 % -------------- %
\begin{equation}\label{pairing}
 \ipG{J\psi_E}{w^-_{\omega,e}}
 =c_+\Big(\frac{2\pi}{|k|}\Big)^{\frac{d-1}2}\frac kE\,\ip{a_E(\omega)}{e},
 \quad|c_+|=1 .
\end{equation}
 % -------------- %
Let $\{e_s(\omega)\}_{s=1}^{n/2}$ be an orthonormal basis of $\ker(k\,\alpha\cdot\omega+m\beta-E)$. Since $a_E(\omega)$ belongs to this space by Lemma~\ref{lem:rellich}, we have $\sum_s|\ip{a_E(\omega)}{e_s(\omega)}|^2=|a_E(\omega)|^2$, and \eqref{pairing} gives
 % -------------- %
$$
 \int_{S^{d-1}}\sum_{s=1}^{n/2}
 \big|\ipG{J\psi_E}{w^-_{\omega,e_s(\omega)}}\big|^2\dd\omega
 =\Big(\frac{2\pi}{|k|}\Big)^{d-1}\frac{k^2}{E^2}\,\|a_E\|^2_{L^2(S^{d-1})} .
$$
 % -------------- %
Using next \eqref{width} and $k/E=|k|/|E|$, we conclude that
 % -------------- %
\begin{align*}
 \Phi(v_E)=\frac kE\,\|a_E\|^2
 & =\frac{|E|\,|k|^{d-2}}{(2\pi)^{d-1}}\int_{S^{d-1}}\sum_{s=1}^{n/2}
 \big|\ipG{J\psi_E}{w^-_{\omega,e_s(\omega)}}\big|^2\dd\omega \\
 & =2\pi\varrho_E\int_{S^{d-1}}\sum_{s=1}^{n/2}
 \big|\ipG{J\psi_E}{w^-_{\omega,e_s(\omega)}}\big|^2\dd\omega .
\end{align*}
 % -------------- %
Finally, we have  $-2\im z(\theta)=-2\theta^2\im a_2+\cO(\theta^4)=\theta^2\Phi(v_E)+\cO(\theta^4)$ by the first part of the theorem and \eqref{width},
which is nothing but \eqref{fgr}.
\end{proof}

\noindent In a single phrase summary, the leaky bag acts as a resonator with the Hamiltonian of tunnelling `strength' $\theta$ whose matrix elements are the boundary pairings $\ipG{J u_+}{w_-}$, and the formula \eqref{fgr} means literally `$2\pi|M_{fi}|^2\times$ density of states' in the physicist's language.

 % -------------- %
\begin{remark}\label{rem:var}
Let us amend the result and its proof with several observations:

\textup{(a)} Returning from $\theta$ to the \emph{original coupling parameters}, for $\lambda=0$ and $t=\operatorname{artanh}(\eta/\tau)$ we have $z(\eta,\tau)=E(t) +\frac{(4+\eta^2-\tau^2)^2}{256}a_2(t)+\cO((4+\eta^2-\tau^2)^3)$, because $\theta=\frac{\varepsilon}{16}\Big(1+\frac{\varepsilon}{8}\Big)+O(\varepsilon^3)$ with respect to $\varepsilon:=4+\eta^2-\tau^2$. Moving along the hyperbola changes only the real eigenvalue $E(t)$ by
Theorem~\ref{thm:boost}; only the transversal motion opens a width, quadratically in the parameter.

\textup{(b)} \emph{Covariance property.} Nothing in Secs.~4--5 depends on $t$, $\rho$ or $\lambda$. For $\lambda=0$ the result is consistent with Theorem~\ref{thm:boost}: if $u'$ is the normalized MIT eigenfunction of the boosted problem, then $u_E=B_{-t}u'/\|B_{-t}u'\|$ and $\|B_{-t}u'\|^2=\cosh t-\sinh t\ip{u'}{\beta u'}$ is the Jacobian of the boost, by the Feynman--Hellmann formula $\dd E_0/\dd m'=\ip{u'}{\beta u'}$.

\textup{(c)} \emph{Degenerate eigenvalues.} If $E$ has multiplicity $r$, with orthonormal eigenfunctions $u_j$, the essentially same proof with a rank-$r$ inversion formula shows that for small $\theta\ne0$ every resonance in $\cU$ is a zero of
 % -------------- %
$$
\det\big[(z-E)\delta_{jl}+\ii\theta^2\ipG{\Theta_r^{-1}\cA_-\psi_l}{J\psi_j}\big]_{j,l=1}^r,\
$$
 % -------------- %
which has $r$ zeros, counted with multiplicity, each of the form $E+\theta^2a+o(\theta^2)$ with $a$ an eigenvalue of $\mathfrak G=\big(-\ii\ipG{J\cA_-(E)\psi_l}{\psi_j}\big)_{jl}$; the numerical range of $\mathfrak G$ lies in $\{z:\im<0\}$ since
$\im\ip{\mathfrak Gc}{c}=-\frac12\Phi(v_{\sum c_l\psi_l})$, and at least one resonance exists; we do not follow this further.

\textup{(d)} \emph{Eigenvalues in the gap.} If such an eigenvalue is simple with $|E|<|m|$ and $E\notin\sigma(T_-)$, then $\cA_-(E)$ is the genuine boundary map. In that case $\Phi=0$, $G(E)\in\R$, and the above reasoning applies with $\cU$ intersecting only the gap; $E$ then moves along the real axis,
 % -------------- %
$$
E(\theta)=E+\theta^2\im\ipG{J\cA_-(E)\psi_E}{\psi_E}+\cO(\theta^4).
$$
 % -------------- %

\textup{(e)} \emph{Resonances of the exterior bag complement.} If $z_0$ is a pole of $\cA_-$ of rank one, $\cA_-=(z-z_0)^{-1}\ipG{\cdot}{\tilde\chi}\chi+$hol., the same reduction shows that the only possible resonance near $z_0$ is $z_0+\theta^2\ipG{\cA_+(z_0)\chi}{\tilde\chi}+\cO(\theta^4)$; we again do not follow this question further.

\textup{(f)} \emph{Massless case.} All the obtained results apply if $m=0$; in that case every bag eigenvalue is embedded and all of them become resonances for nonzero $\theta$.
\end{remark}

%%%%%%%%%%%%%%%%%%%%%%%%%%%%%%%%%%%%%%%%%%%%%%
\section{The disc and the ball: exact equation}
\label{sec:fullsymm}

As an example, consider bags of maximum symmetry. Let $\Omega=\{x:|x|<R\}$, so that $\nu=\hat x$ and $J=\alpha\cdot\hat x$ on $\Gamma$, and let $\lambda=0$. We use the standard representations $\alpha_j=\sigma_j$, $\beta=\sigma_3$ for $d=2$ and $\alpha_j=\begin{psmallmatrix}0&\sigma_j\\ \sigma_j&0\end{psmallmatrix}$, $\beta=\begin{psmallmatrix}1&0\\0&-1\end{psmallmatrix}$ for $d=3$. Since the singular interaction $V$ depends on $x$ only through $\alpha\cdot\hat x$, the operators $H_\theta$ and $T_\pm$ commute with the rotations generated by the total angular momentum, and decompose into partial waves.

%%%%%%%%%%%%%%%%%%%%%%%%%%%%%%%%%%%
\subsection{Symmetry decomposition}

Concerning the \emph{disc}, for $l\in\mathbb Z$ we use spinors of the form
 % -------------- %
$$
 u(r,\phi)=\big(a(r)\,\ee^{\ii l\phi},\ \ii\,b(r)\,\ee^{\ii(l+1)\phi}\big)\,;
$$
 % -------------- %
writing $\sigma\cdot\nabla=(\sigma\cdot e_r)\partial_r+(\sigma\cdot e_\phi)r^{-1}\partial_\phi$,  one checks that $(D_m-z)u=0$ is equivalent to
 % -------------- %
\begin{equation}\label{radial2}
 a'-\frac lr\,a+(z+m)\,b=0,\qquad b'+\frac{l+1}r\,b-(z-m)\,a=0 .
\end{equation}
 % -------------- %
In case of the \emph{ball}, let $\Omega^\mu_{jl}$, $j=l\pm\frac12$, $\mu=-j,\dots,j$, be\ the spinor spherical harmonics, orthonormal in $L^2(S^2;\C^2)$, with
$\sigma\cdot L\,\Omega^\mu_{jl}=l\,\Omega^\mu_{jl}$ for $j=l+\frac12$ and $\sigma\cdot L\,\Omega^\mu_{jl}=-(l+1)\,\Omega^\mu_{jl}$ for $j=l-\frac12$;
recall that $\sigma\cdot\hat x\,\Omega^\mu_{jl}$ is a unit vector in the span of the harmonics with the same $j,\mu$ and the orbital momentum $2j-l$. Using the Ansatz
 % -------------- %
$$
 u(x)=\big(a(r)\,\Omega^\mu_{jl}(\hat x),\ \ii\,b(r)\,
 \sigma\cdot\hat x\,\Omega^\mu_{jl}(\hat x)\big).
$$
 % -------------- %
together with $\sigma\cdot\nabla=(\sigma\cdot\hat x)\big(\partial_r-r^{-1}\sigma\cdot L\big)$, we see that the equation $(D_m-z)u=0$ is equivalent to
 % -------------- %
\begin{equation}\label{radial3}
\begin{aligned}
 j=l+\tfrac12:&\qquad a'-\frac lr\,a+(z+m)\,b=0,&\quad b'+\frac{l+2}r\,b-(z-m)\,a&=0,\\
 j=l-\tfrac12:&\qquad a'+\frac{l+1}r\,a+(z+m)\,b=0,&\quad b'-\frac{l-1}r\,b-(z-m)\,a&=0 .
\end{aligned}
\end{equation}
 % -------------- %
Put now $k=k(z)$ and $c=k/(z+m)$, so that $c\,k=z-m$. By the recurrence relations for the (cylindrical and spherical) Bessel functions, the solutions of
\eqref{radial2} and of the first line of \eqref{radial3} which are regular at the origin, resp.\ $z$-outgoing, are the multiples of
 % -------------- %
$$
 F_+^{(l)}=\big(\mathcal{J}_l(kr),\,c\,\mathcal{J}_{l+1}(kr)\big),\quad
 F_-^{(l)}=\big(\mathcal{H}_l(kr),\,c\,\mathcal{H}_{l+1}(kr)\big),
$$
 % -------------- %
with $(\mathcal J,\mathcal H)=(J_l,H^{(1)}_l)$ for $d=2$ and $(j_l,h^{(1)}_l)$ for $d=3$. For the second line of \eqref{radial3} they are $(j_l,-c\,j_{l-1})(kr)$ and $(h^{(1)}_l,-c\,h^{(1)}_{l-1})(kr)$, and everything below holds with the obvious changes. We write the boundary values of the above $F_\pm^{(l)}$ as $F_\pm=(a_\pm,b_\pm)$; for brevity we do not indicate the argument $kR$ at the boundary and use the index $l$ only if necessary.

%%%%%%%%%%%%%%%%%%%%%%%%%%%%%%%%
\subsection{The reduced algebra}

To see how the transmission conditions reduce, we identify in every partial wave $u$ with $F=(a,b)\in\C^2$. A direct computation gives $J u\simeq(\ii b,-\ii a)$ and $\beta u\simeq(a,-b)$ in both dimensions, in other words
 % -------------- %
\begin{equation}\label{red-alg}
 J\simeq-\sigma_2,\quad\beta\simeq\sigma_3,\quad
 S=\ii\rho J\beta\,\ee^{t\beta}\simeq\rho\,\sigma_1\ee^{t\sigma_3}:\
 (a,b)\mapsto\rho\,\big(\ee^{-t}b,\ \ee^{t}a\big),
\end{equation}
 % -------------- %
where $t$ is the boost parameter, and for two spinors $u,w$ of the same partial wave with the boundary values $F,G$ we have
 % -------------- %
\begin{equation}\label{red-form}
 \ipG{Ju}{w}=-|\Gamma|_\ast\,\ip{\sigma_2F}{G}_{\C^2},\quad
 |\Gamma|_\ast=2\pi R\;\;\text{for }d=2,\;\; |\Gamma|_\ast=R^2\;\;\text{for }d=3,
\end{equation}
 % -------------- %
the difference being due to the normalization of the angular functions. In what follows, we put $\rho=1$. From \eqref{red-alg}, we get
 % -------------- %
$$
 P_\pm F=\tfrac12\big(a\pm\ee^{-t}b\big)\,(1,\pm\ee^{t}),
$$
 % -------------- %
so that $\ran P_\pm=\{b=\pm\ee^ta\}$, and the bag operators are given by
 % -------------- %
\begin{equation}\label{bagcond}
 T_+:\ b_+=\ee^t\,a_+,\quad\; T_-:\ b_-=-\ee^t\,a_-\quad\text{at }r=R .
\end{equation}
 % -------------- %
For $t=0$ and the ball partial waves with $j=l+\frac12$, and for all partial waves of the disc, $E$ is thus an eigenvalue of the MIT bag iff $\mathcal J_l(kR)=c\,\mathcal J_{l+1}(kR)$, and $z$ is a resonance of the bag complement iff $\mathcal H_l(kR)+c\,\mathcal H_{l+1}(kR)=0$.

%%%%%%%%%%%%%%%%%%%%%%%%%%%%%%%%%%%%%%%%
\subsection{The characteristic equation}

A resonant state of $H_\theta$ in the given partial wave is $A\,F_+$ for $r<R$ and $B\,F_-$ for $r>R$ with $(A,B)\ne(0,0)$. By the formula for
$P_\pm$, the transmission condition \eqref{tctheta} reads in this case
 % -------------- %
$$ %\begin{equation}\label{tc-red}
 A\,(a_+-\ee^{-t}b_+)=\theta\,B\,(a_--\ee^{-t}b_-),\quad
 B\,(a_-+\ee^{-t}b_-)=\theta\,A\,(a_++\ee^{-t}b_+),
$$ %\end{equation}
 % -------------- %
and a nontrivial solution exists iff the determinant of this system of equations vanishes. Writing $c_t:=\ee^{-t}c=k\,\ee^{-t}/(z+m)$, the resonances in the channel are the zeros in $\cD$ of
 % -------------- %
\begin{equation}\label{exact}
 \big(\mathcal J_l-c_t\,\mathcal J_{l+1}\big)\big(\mathcal H_l+c_t\,\mathcal H_{l+1}\big)
 -\theta^2\,\big(\mathcal J_l+c_t\,\mathcal J_{l+1}\big)\big(\mathcal H_l-c_t\,\mathcal H_{l+1}\big)
 \qquad\text{at }kR .
\end{equation}
 % -------------- %
Note that $c_t=k/(z'+m')$ with $z',m'$ from \eqref{boost}, because $z'+m'=\ee^t(z+m)$, in accordance with Theorem~\ref{thm:boost}. The function \eqref{exact} depends on $\theta^2$ only, factorizes at $\theta=0$ into the two bag conditions \eqref{bagcond}, and in the absence of the shell interaction, that is, $\theta=1$, it equals $2c_t(\mathcal J_l\mathcal H_{l+1}-\mathcal J_{l+1}\mathcal H_l)$, a multiple of the Wronskian, which has no zeros.

%%%%%%%%%%%%%%%%%%%%%%%%%%%%%%%%%%%%%%%%%%%%%%%%%%%%%%%
\subsection{The coefficient \texorpdfstring{$a_2$}{a2}}

Let $E$ be an eigenvalue of $T_+$ in the given partial wave and $u_E=N^{-1}F_+$ the corresponding normalized eigenfunction, where
 % -------------- %
$$
 N^2=\|F_+\|^2:=\int_0^R\big(a_+(r)^2+b_+(r)^2\big)\,w_d(r)\,\dd r,\quad
 w_2(r)=2\pi r,\quad w_3(r)=r^2 .
$$
 % -------------- %
By \eqref{bagcond}, $\psi_E\simeq p\,(1,\ee^t)$ with $p=a_+(R)/N$. The outgoing solution $B\,F_-$ with $P_+(BF_-)=\psi_E$ has $B=2p/(a_-+\ee^{-t}b_-)$, and its $P_-$ component is $p\,\frac{a_--\ee^{-t}b_-}{a_-+\ee^{-t}b_-}\,(1,-\ee^t)$. Hence $\cA_-(z)$ acts in this channel as
 % -------------- %
$$ %\begin{equation}\label{Aminus-red}
 \cA_-(z):\ (1,\ee^t)\longmapsto
 \frac{\mathcal H_l-c_t\,\mathcal H_{l+1}}{\mathcal H_l+c_t\,\mathcal H_{l+1}}\,(1,-\ee^t).
$$ %\end{equation}
 % -------------- %
Since $-\sigma_2(1,-\ee^t)=-\ii\,(\ee^t,1)$ and $\ip{(\ee^t,1)}{(1,\ee^t)}=2\ee^t$, formula \eqref{red-form} gives $\ipG{J\cA_-\psi_E}{\psi_E} =-2\ii\,\ee^t\,|\Gamma|_\ast\,p^2\,\cA_-$, and \eqref{a2} becomes
 % -------------- %
\begin{equation}\label{a2disc}
 a_2=-\,\frac{2\,\ee^t\,|\Gamma|_\ast\,a_+(R)^2}{\|F_+\|^2}\;
 \frac{\mathcal H_l-c_t\,\mathcal H_{l+1}}{\mathcal H_l+c_t\,\mathcal H_{l+1}}\bigg|_{kR,\ z=E}.
\end{equation}
 % -------------- %
Equivalently, in the boosted variables $g=B_tf$ of Theorem~\ref{thm:boost}, where the interior solution is $(\mathcal J_l,c_t\mathcal J_{l+1})(kr)$ and
$f=(\ee^{-t/2}\mathcal J_l,\ee^{t/2}c_t\mathcal J_{l+1})$, the prefactor is $-2|\Gamma|_\ast\mathcal J_l(kR)^2/\|F_+\|_t^2$ with $\|F_+\|_t^2=\int\big[\cosh t\,(a^2+b^2)-\sinh t\,(a^2-b^2)\big]w_d\,\dd r$, $(a,b)=(\mathcal J_l,c_t\mathcal J_{l+1})$.

%%%%%%%%%%%%%%%%%%%%%%%%%%%
\subsection{Multiplicities}

For the disc each $l\in\mathbb Z$ labels a one-dimensional angular space, and Theorem~\ref{thm:main} applies directly to every eigenvalue of $T_+$ which is
simple, i.e.\ which belongs to one partial wave only. For the ball every eigenvalue of $T_+$ has the multiplicity at least $2j+1\ge2$, so that
Theorem~\ref{thm:main} cannot be applied to $H_\theta$ itself. However, the subspaces with fixed $(j,l,\mu)$ reduce $H_\theta$ and $T_\pm$, the arguments
of Sections~\ref{sec:bmaps}--\ref{sec:fermi} can be repeated in each of them, and an eigenvalue $E$ which is simple in the sector gives rise to one simple pole $z(\theta)$ of the reduced resolvent. Thus $H_\theta$ has near $E$ a single resonance $z(\theta)$, independent of $\mu$, whose multiplicity is $2j+1$, in accordance with Remark~\ref{rem:var}(c): the matrix $\mathfrak G$ there is $a_2$ times the identity.

%%%%%%%%%%%%%%%%%%%%%%%%%%%%%%%%%%%%%%%%%%%%%%%%%%%%%%%%%%%%%%%
\subsection{Example: the lowest state of the massless MIT ball}

Let $d=3$, $m=0$, $t=0$, $l=0$ and $j=\frac12$. Then $c=1$ and, denoting $x=kr$, we have
 % -------------- %
$$
 j_0=\frac{\sin x}{x},\quad j_1=\frac{\sin x}{x^2}-\frac{\cos x}{x},\quad
 h^{(1)}_0=-\ii\,\frac{\ee^{\ii x}}{x},\quad
 h^{(1)}_1=-\frac{\ee^{\ii x}(x+\ii)}{x^2}.
$$
 % -------------- %
The bag condition $j_0=j_1$ is $\tan x=x/(1-x)$, with the lowest root $x_0=2.0427869\dots$, so that $E=x_0/R$. Furthermore,
 % -------------- %
$$
 \|F_+\|^2=k^{-3}\int_0^{x}(j_0^2+j_1^2)\,y^2\dd y
 =k^{-3}\Big(x-\frac{\sin^2x}{x}\Big),\quad
 \frac{h_0-h_1}{h_0+h_1}=\frac{-1+2\ii x^2}{2x^2+2x+1},
$$
 % -------------- %
and on the bag condition $\sin^2x=x^2/(2x^2-2x+1)$. Inserting this into \eqref{a2disc} we get
 % -------------- %
$$ %\begin{equation}\label{ball-ground}
 a_2=\frac{x_0}{R}\;\frac{1-2\ii x_0^2}{(x_0-1)(2x_0^2+2x_0+1)}
 \approx\frac{0.14585-1.21725\,\ii}{R},
$$ %\end{equation}
 % -------------- %
that is, the width $-2\im z(\theta)=\dfrac{4x_0^3}{R\,(x_0-1)(2x_0^2+2x_0+1)}\,\theta^2+\cO(\theta^4) \approx2.4345\,\theta^2/R$.

%%%%%%%%%%%%%%%%%%%%%%%%%%%%%%%%%%%%%%%%%%%%%%%%%%%%%%%%%%
\section{Comparison with the mass-barrier model of Dumant}
\label{sec:dumant}

%%%%%%%%%%%%%%%%%%%%%%%%%%%%%%
\subsection{High mass barrier}

In a recent paper, H.~Dumant \cite{Dum3} analyzes Dirac operator with steplike mass term supported away of a bounded region $\Omega$ with smooth boundary $\Sigma$, namely $H(M)=D_1+M\,1_{\R^3\setminus\Omega}\beta$ in $H^1(\R^3)$, and compares it with the MIT bag operator $D$ in $\Omega$ (in our notation $t=0$, $\rho=1$) for large mass $M$. He proves, in particular, the existence of boundary layer \cite[Thms.~2.1,~2.6]{Dum3} and the asymptotics of resonances of the `high' bounded obstacle in the infinite mass limit \cite[Thm.~3.9]{Dum3} in correspondence to the exterior MIT bag \cite[Thm.~3.9]{Dum3}.

What is most important for us here, is the third main result of the paper, \cite[Prop.~4.2, Thm.~4.4]{Dum3}, describing a `well in the island' situation in which $\Omega=\Omega_i\cup\Omega_e$ with a compact barrier $\mathcal O=\R^3\setminus\Omega$ between them. Using an analytic distortion, the resonances are identified with eigenvalues of the distorted operator which tend to the bag eigenvalues $\lambda_\infty$ in the infinite mass limit: for every $\varepsilon>0$ there is a constant $C_\varepsilon$ such that the bound
 % -------------- %
\begin{equation}\label{dumbound}
 |\im\lambda(M)|\le C_\varepsilon\,\ee^{-M(d(\Omega_i,\Omega_e)-\varepsilon)} .
\end{equation}
 % -------------- %
holds. This naturally calls for structural comparison with results of the previous sections:

 % -------------- %
\begin{center}\small
\begin{tabular}{@{}>{\raggedright}p{0.2\textwidth}>{\raggedright}p{0.35\textwidth}>{\raggedright\arraybackslash}p{0.37\textwidth}@{}}
\toprule
&mass barrier of \cite{Dum3}& our nearly confining shell \\
\midrule
small parameter & $1/M$ & $\theta=\frac{1-\kappa}{1+\kappa}$\\
 % -------------- %
limit operator & MIT bag in $\Omega$, zero in the barrier & $T_+\oplus T_-$, generalized bags\\
 % -------------- %
resolvent & $\cO(M^{-1/2})$ in norm (boundary layer); $U/M$ inside $\Omega$ & exact formula \eqref{krein}; $\cO(\theta)$ term off-diagonal, no layer\\
 % -------------- %
real shift of a bag eigenvalue & $\nu/(2M)$, $\nu=\ip{\psi}{(T-\lambda_\infty)\psi}_\Sigma$ & $\theta^2\re a_2$\\
 % -------------- %
width & beyond all orders in $1/M$; bound \eqref{dumbound} & $\theta^2\Phi(v_E)$, golden rule \eqref{fgr}\\
 % -------------- %
exterior-bag resonances & exist, shift $\nu/(2M)$ & candidate shift $\cO(\theta^2)$, Remark~\ref{rem:var}(e)\\
 % -------------- %
embedded eigenvalues of the perturbed operator & none ($H(M)$ has purely continuous spectrum) & none for every $\theta\ne0$ (Theorem~\ref{thm:noemb})\\
 % -------------- %
method & analytic distortion, Kato reduction, Agmon estimate & boundary maps, analytic Fredholm, scalar reduction\\
 % -------------- %
scope & $d=3$, $m=1$, scalar barrier, any geometry & $d=2,3$, any $m$, whole hyperboloid, any geometry\\
\bottomrule
\end{tabular}
\end{center}
 % -------------- %

\noindent The $1/M$ effects in \cite{Dum3} come from the part of the state inside the barrier, a layer of depth $1/M$; they are real for an interior eigenvalue. Our infinitely thin shell has no counterpart of them; here the first correction is $\cO(\theta^2)$ and odd orders vanish. The width is in both models the square of the amplitude for crossing the wall: in \cite{Dum3} only terms containing both the interior and the exterior resolvent contribute to $\im\lambda$, cf.~proof of Theorem~4.4 there); in our case it is the off-diagonal structure of \eqref{krein}.

%%%%%%%%%%%%%%%%%%%%%%%%%%%%%%%%%%%%%%%%%%%%%%%%%%%%%%%%%%%%%%%%%%%%%%%%%%%%%%%%%%%%%%%%
\subsection{Shrinking barriers: \texorpdfstring{$\theta$}{theta} is the tunnelling amplitude}

For the family $\frac1\varepsilon q(\mathrm{dist}/\varepsilon)V$ of squeezed potentials with $\int q(\delta)\,\dd\delta=1$ and $V=\eta+\tau\beta +\lambda\ii\beta(\alpha\cdot\nu)$, where $d=\eta^2-\tau^2-\lambda^2$, the limit $\varepsilon\to0$ is known to be a shell with renormalized couplings $\hat V=\frac{\tanh(\sqrt{-d}/2)}{\sqrt{-d}/2}V$ for $d<0$, with $\hat d=-4\tanh^2(\sqrt{-d}/2)>-4$ \cite[Thm.~2.5]{CLMT}; see \cite{BHS1,BHS2,MP2,Zr1} for $d=3$ and norm resolvent versions. Hence $\hat\kappa=\tanh(\frac12\sqrt{-d})$ which yields
 % -------------- %
\begin{equation}\label{dict}
 \theta=\frac{1-\tanh(\frac12\sqrt{-d})}{1+\tanh(\frac12\sqrt{-d})}
 =\ee^{-\sqrt{\tau^2+\lambda^2-\eta^2}} .
\end{equation}
 % -------------- %
For a mass barrier of height $M$ and thickness $\ell$, we get $\tau=M\ell$ and $\theta=\ee^{-M\ell}$: the detuning parameter is the WKB amplitude for crossing the
barrier, with the confinement occurring for $M\ell=\infty$, cf.~\cite{SL,Zr2}):  Theorem~\ref{thm:main} gives the width $\ee^{-2M\ell}\Phi(v_E)$. The generalized
barriers $\rho M(\sinh t+\beta\cosh t)$ of \cite[Thm.~4.5]{DP} give the same $\theta$ and the bag with parameters $(t,\rho)$.

%%%%%%%%%%%%%%%%%%%%%%%%%%%%%%%%%%%%%%%%%%%%%%%%%%%%%%%%%%%%%%%%%%%%%
\subsection{Thick barriers: an exact equation for concentric spheres}

Consider now the regime $M\to\infty$ in the particular case thick spherical shell, $\Omega_i=\{x:|x|<R\}$, $\Omega_e=\{x:|x|>R'\}$ with $R'=R+\ell$, and general mass $m$. We restrict our attention to $H(M)=D_m+M\chi_{\{x:R<|x|<R'\}}\beta$ in the partial wave $j=\frac12$ and as in Sec.~\ref{sec:fullsymm} we use the Ansatz  $f=(a(r)\chi,\ii b(r)\,\sigma\!\cdot\!\hat x\,\chi)$, then in view of \eqref{radial3} the equation $(H(M)-z)f=0$ reads
 % -------------- %
\begin{equation}\label{radial}
 a'=-(z+\mu)\,b,\quad b'+\tfrac2rb=(z-\mu)\,a,\quad \mu=m+M\chi_{\{x:R<|x|<R'\}}(r).
\end{equation}
 % -------------- %
\begin{proposition}\label{prop:ball}
Denote $\varkappa=\sqrt{(m+M)^2-z^2}$ and $q_\pm(r)=\dfrac{\varkappa\pm1/r}{z+m+M}$. Furthermore, fix $(a_i,b_i)=(j_0,c\,j_1)(kR)$ and $(a_e,b_e)=(h^{(1)}_0,c\,h^{(1)}_1)(kR')$, again with $c=k/(z+m)$. Then:

\textup{(i)} For $z\in\cD$ with $|z|<m+M$ there is a nontrivial solution of equations \eqref{radial} that is regular at zero, continuous, and outgoing, i.e. a resonant state in this channel, iff
 % -------------- %
\begin{equation}\label{twosurf}
 \big(q_+(R)\,a_i-b_i\big)\big(q_-(R')\,a_e+b_e\big)
 =\ee^{-2\varkappa\ell}\,\big(q_-(R)\,a_i+b_i\big)\big(q_+(R')\,a_e-b_e\big).
\end{equation}
 % -------------- %

\textup{(ii)} Let $E$, $|E|>|m|$, be an eigenvalue of the MIT bag in $\Omega_i$ in this channel, that is, $a_i=b_i$ at $z=E$). For $M$ large there is exactly one point $\lambda(M)$ near $E$ carrying a resonant state, and
 % -------------- %
\begin{align}
 \re\lambda(M)&=E+\frac{\nu}{2M}+\cO(M^{-2}),\quad
 \frac\nu2=\Big(\frac1R-E\Big)\frac{R^2j_0(kR)^2}{\|F_+\|^2},\label{realshift}\\
 \im\lambda(M)&=\ee^{-2(M+m)\ell}\Big(\im a_2^{(\ell)}+\cO(M^{-1})\Big),\quad
 a_2^{(\ell)}:=-\frac{2R^2j_0(kR)^2}{\|F_+\|^2}\,
 \frac{h_0-c\,h_1}{h_0+c\,h_1}\bigg|_{kR'},\label{thick}
\end{align}
 % -------------- %
with $\|F_+\|^2=\int_0^R\big(j_0(kr)^2+c^2j_1(kr)^2\big)r^2\dd r$, $k=k(E)$, and $\im a_2^{(\ell)}<0$.
\end{proposition}
 % -------------- %
\begin{proof}
(i) Let $F,G$ be two solutions of equations \eqref{radial} with the same $z,\mu$, so that the Wronskian $r^2(a_Fb_G-b_Fa_G)$ is constant. In the barrier, $R<r<R'$,  the radial system (8.2) with $\mu=m+M$ has two spinorial solutions $G_\pm=\big(a_{G_\pm}(r)\chi,\ \mathrm i\,b_{G_\pm}(r)\,\sigma\cdot\hat x\,\chi\big)$ in which
 % -------------- %
$$
a_{G_\pm}(r)=\frac{\mathrm e^{\mp\varkappa r}}{r},\quad
b_{G_\pm}(r)=\pm\,q_\pm(r)\,\frac{\mathrm e^{\mp\varkappa r}}{r}
=\pm\,\frac{(\varkappa r\pm1)\,\mathrm e^{\mp\varkappa r}}{(z+m+M)\,r^2}\,;
$$
 % -------------- %
we have  $r^2w[G_+,G_-]=-\frac{2\varkappa}{z+m+M}\neq0$, so they are linearly independent and a general solution is their linear combination, $G_++\beta G_-$. The solutions outside the barrier are
 % -------------- %
\begin{align*}
& a_{F_+}(r)=j_0(kr)=\frac{\sin kr}{kr},\quad
b_{F_+}(r)=c\,j_1(kr)=\frac{k}{z+m}\Big(\frac{\sin kr}{(kr)^2}-\frac{\cos kr}{kr}\Big) \\
& a_{F_-}(r)=h^{(1)}_0(kr)=-\mathrm i\,\frac{\mathrm e^{\mathrm ikr}}{kr},\quad
b_{F_-}(r)=c\,h^{(1)}_1(kr)=-\frac{k}{z+m}\,\frac{(kr+\mathrm i)\,\mathrm e^{\mathrm ikr}}{(kr)^2}.
\end{align*}
 % -------------- %
for $r<R$ and $r>R'$, respectively. A resonant state is composed of these, with the requirement of continuity to remain in $H^1$. Since $w[F,G]=a_Fb_G-b_Fa_G$,
continuity at $R$ gives $\alpha:\beta=w[F_+,G_-](R):-w[F_+,G_+](R)$ and continuity at $R'$ requires $w[F_-,\alpha G_++\beta G_-](R')=0$, i.e.\ $w[F_+,G_-](R)\,w[F_-,G_+](R')=w[F_+,G_+](R)\,w[F_-,G_-](R')$, which is \eqref{twosurf} after inserting $G_\pm$.

(ii) Write \eqref{twosurf} as $X(z)Y(z)=\epsilon(z)Z(z)$, $\epsilon=\ee^{-2\varkappa\ell}$, all functions being holomorphic near $E$ and depending on $M$. In the regime  $M\to\infty$, we have  $q_\pm(r)=1+(\pm r^{-1}-z)M^{-1}+\cO(M^{-2})$ uniformly near $E$, and consequently,  $X\to f_0:=a_i-b_i$, $Y\to a_e+b_e$ and $Z\to(a_i+b_i)(a_e-b_e)$. For two solutions $(a_j,b_j)$ of \eqref{radial} with $\mu=m$ and energies $z_j$, $j=1,2$, a direct computation gives
$\frac{\dd}{\dd r}\big[r^2(a_1b_2-b_1a_2)\big]=(z_2-z_1)\,r^2(a_1a_2+b_1b_2)$, hence for solutions regular at the origin
 % -------------- %
$$
 R^2(a_1b_2-b_1a_2)(R)=(z_2-z_1)\int_0^R(a_1a_2+b_1b_2)\,r^2\dd r .
$$
 % -------------- %
We apply this to $(a_2,b_2)=F_+(\cdot\,;z)$ and $(a_1,b_1)=F_+(\cdot\,;E)$, for which $a_1(R)=b_1(R)=j_0(kR)$, $k=k(E)$. The left-hand side equals
$-R^2j_0(kR)f_0(z)$, and since $f_0(E)=0$, dividing by $z-E$ and letting $z\to E$ we get
 % -------------- %
\begin{equation} \label{f0prime}
 f_0'(E)=-\frac{\|F_+\|^2}{R^2\,j_0(kR)}\neq0\,;
\end{equation}
 % -------------- %
note that $j_0(kR)\ne0$, because otherwise $a_1(R)=b_1(R)=0$ and $F_+(\cdot\,;E)$ would vanish identically. Turning to the exterior factor, we have $Y_0(E):=(a_e+b_e)(E)\neq0$, since otherwise the outgoing solution $F_-$ would satisfy $b_-=-a_-$ at $r=R'$, so the corresponding spinor $v\ne0$ would be an $E$-outgoing solution of $(D_m-E)v=0$ in $\{|x|>R'\}$ with $P_+v=0$ on the sphere. Then $\Phi(v)=0$ would hold by \eqref{iso}, which contradicts Lemma~\ref{lem:rellich}.

Let us next choose a closed disc $\overline{\cU}\subset\cD$ centred at $E$ on which $Y_0\ne0$ and $f_0$ has no zero other than $E$; this zero is simple because $f_0'(E)\ne0$. As $M\to\infty$, we have
 % -------------- %
$$
 \varkappa=M+m+\cO(M^{-1}),\qquad
 q_\pm(r)=1+\frac{\pm r^{-1}-z}{M}+\cO(M^{-2})
$$
 % -------------- %
uniformly in $z\in\overline\cU$, together with the derivatives. Hence the indicated convergence, $X\to f_0$, $Y\to Y_0$ and $Z\to Z_0:=(a_i+b_i)(a_e-b_e)$, is uniform on
$\overline\cU$, again with the derivatives; in particular, $|Y|\ge c_0>0$ holds on $\overline\cU$ and $|X|\ge c_1>0$ on $\partial\cU$ for $M$ large enough. Moreover,
 % -------------- %
$$
 X(z)=f_0(z)+\frac{(R^{-1}-z)\,a_i(z)}{M}+O(M^{-2}) ,
$$
 % -------------- %
and by the Rouch\'e theorem, $X$ has for $M$ large exactly one zero $E_M$ in $\cU$, and it is simple. For real $z$ near $E$ the numbers $k$, $c$, $\varkappa$, and thus $a_i$, $b_i$ and $q_+(R)$, are real, so that $\overline{X(\bar z)}=X(z)$ and the zeros of $X$ are symmetric with respect to the real axis; it means that $E_M\in\R$. Expanding $X(E_M)=0$ at $E$ and using $a_i(E)=j_0(kR)$ and the above formula for $f_0'(E)$, we get
 % -------------- %
$$
 E_M=E-\frac{(R^{-1}-E)\,j_0(kR)}{M\,f_0'(E)}+\cO(M^{-2})
 =E+\frac1M\Big(\frac1R-E\Big)\frac{R^2j_0(kR)^2}{\|F_+\|^2}+\cO(M^{-2}),
$$
 % -------------- %
and $X'(E_M)=f_0'(E)+\cO(M^{-1})$.

The zero we are interested in is that of $XY-\epsilon Z$. For $M$ large enough it is unique: on $\overline\cU$ we have $|\epsilon(z)|=\ee^{-2\ell\re\varkappa(z)}\le C\,\ee^{-2(M+m)\ell}$, while $|XY|\ge c_0c_1$ on $\partial\cU$ and $Z$ is bounded, so one can employ the Rouch\'e theorem again to infer that $XY-\epsilon Z$ vanishes at a single point of $\lambda(M)\in\cU$, and by part (i) it is the only one which carries a resonant state. To locate it, we write the equation as $X(z)=\epsilon(z)\,Z(z)/Y(z)$. Since $E_M$ is a simple zero of $X$ with $X'(E_M)$ bounded away from zero, this gives first $|\delta|=\cO(\ee^{-2(M+m)\ell})$ for $\delta=\lambda(M)-E_M$, and using the equation again with $X(\lambda(M)) =X'(E_M)\delta+\cO(\delta^2)$ and the fact that the functions $\epsilon$, $Z/Y$ have bounded logarithmic derivatives on $\cU$, we get
 % -------------- %
$$
 \lambda(M)-E_M=\epsilon(E_M)\,\frac{Z(E_M)}{X'(E_M)\,Y(E_M)}\,
 \big(1+\cO(\ee^{-2(M+m)\ell})\big).
$$
 % -------------- %
This relation shows that $\re\lambda(M)=E_M+\cO(\ee^{-2(M+m)\ell})$, which is \eqref{realshift}. Next, $E_M$, $\epsilon(E_M)$ and $X'(E_M)$ are real, and $\varkappa(E_M)=M+m+\cO(M^{-1})$ gives $\epsilon(E_M) =\ee^{-2(M+m)\ell}\big(1+\cO(M^{-1})\big)$. At $z=E$ we have $a_i=b_i=j_0(kR)$, so using \eqref{f0prime} we obtain
 % -------------- %
$$
 \frac{Z_0(E)}{f_0'(E)\,Y_0(E)}
 =\frac{2j_0(kR)}{f_0'(E)}\,\frac{a_e-b_e}{a_e+b_e}
 =-\frac{2R^2j_0(kR)^2}{\|F_+\|^2}\,
 \frac{h_0-c\,h_1}{h_0+c\,h_1}\bigg|_{kR'}=a_2^{(\ell)},
$$
 % -------------- %
and $Z(E_M)/(X'(E_M)Y(E_M))=a_2^{(\ell)}+\cO(M^{-1})$; taking the imaginary part we arrive at \eqref{thick}. Finally, denoting $x=kR'$, we have $h_0\overline{h_1}=(1+\ii x)/x^3$, and consequently
 % -------------- %
$$
 \im\frac{a_e-b_e}{a_e+b_e}=\frac{2\im(a_e\overline{b_e})}{|a_e+b_e|^2}
 =\frac{2c}{(kR')^2\,|a_e+b_e|^2}>0,
$$
 % -------------- %
because $c=k/(E+m)>0$ holds for $kE>0$, $|E|>|m|$; this means that $\im a_2^{(\ell)}<0$.
\end{proof}

To give meaning to this result, note that identifying resonant states with outgoing solutions as in Lemma~\ref{lem:resstate}, the resonance near $E$ the existence of which is established in \cite{Dum3} is nothing but $\lambda(M)$, and the equation \eqref{twosurf} determining the latter coincides with \eqref{exact} under three modifications: (i) $\theta^2$ is replaced by $\ee^{-2\varkappa\ell}$, (ii) the two bag factors live on different spheres, and what is most important, (iii) the conditions $b=q_+(R)a$, $b=-q_-(R')a$ are those of \emph{generalized} bags with the boost parameters $t_i=\log q_+(R)$ and $t_e=\log q_-(R')$ (in the reduced variables, $S_{t,1}$ is
$b=\ee^ta$). Thus at finite values $M$ of the mass barrier, Dumant's spherical model is exactly a two-surface nearly confining shell with energy-dependent parameters: his $1/M$ correction is a motion \emph{along} the Duran--Pankrashkin hyperbola by $t\simeq(R^{-1}-E)/M$, determined by the shell curvature and the energy, and his exponentially small width is our $\theta^2$-effect. On the sphere $T=\beta\,(\Sigma\cdot L)/R$, and
$\ip{\psi}{(T-E)\psi}_\Sigma$ evaluates to the $\nu$ of \eqref{realshift}, so \eqref{realshift} agrees with \cite[Thm.~3.9]{Dum3}. Formula \eqref{thick} shows that in this example
 % -------------- %
$$
 \lim_{M\to\infty}\frac{-\log|\im\lambda(M)|}{M}=2\ell=2\,d(\Omega_i,\Omega_e),
$$
 % -------------- %
so \eqref{dumbound} holds but is not optimal, by a factor two in the exponent. The rate involves $M+m$, which the shrinking-shell dictionary \eqref{dict} does not show. We considered the channel $j=\frac12$ for simplicity; other partial waves for a spherical shell can ve treated in the analogous way, replacing $\ee^{\mp\varkappa r}/r$ by the modified spherical Bessel functions.
 % -------------- %
\begin{conjecture} \label{genDum}
In the setting of \cite{Dum3}, $\lim_{M\to\infty}-M^{-1}\log|\im\lambda(M)|=2\,d(\Omega_i,\Omega_e)$ holds for a general smooth geometry, with a prefactor given by a golden rule of type \eqref{fgr} localized at the minimal geodesics between $\partial\Omega_i$ and $\partial\Omega_e$.
\end{conjecture}
 % -------------- %

%%%%%%%%%%%%%%%%%%%%%%%%%%%%%
\section{Concluding remarks}

We have established the resonance behavior for Dirac operators with shell interactions whose parameters differ slightly from those of the generalized bag models, in particular, the absence of embedded eigenvalues and real resonances for $\theta\ne0$, the golden-rule expression of the resonance widths, and the congruence along hyperbolas in the parameters space; we have also found a relation of these results to the spherical mass shell model of \cite{Dum3}.

Naturally, a number of questions remain open. For instance, to name just a few, the counting statement in the degenerate case mentioned in Remark~\ref{rem:var}(c), Fredholm theory of $\Theta$ beyond small values of $\theta$, a a congruence possibility for $\lambda\neq0$, the behavior around the thresholds $z=\pm m$, or non-smooth leaky bags analogous to \cite{BKMP}. In relation to the mass-shell model, one can think of the Conjecture~\ref{genDum} or about shells of a non-rectangular profile.

%%%%%%%%%%%%%%%%%%%%%%%%%%%%%%%%%%%%%
\subsection*{The AI usage disclosure}

The problem statement and the solution strategy belong to the author, individual steps of the argument have been worked out in a dialogue with Anthropic Claude which was also used to complete the list of references. All AI suggestions were verified and the text written by the author who is fully accountable for its correctness.

%%%%%%%%%%%%%%%%%%%%%%%%%%%%%%%
\subsection*{Data availability}

The manuscript has no associated data.

%%%%%%%%%%%%%%%%%%%%%%%%%%%%%%
\subsection*{Acknowledgements}

The work was supported by the Czech Science Foundation grant 27-25934S.

%%%%%%%%%%%%%%%%%%%%%%%%%%%%%%%%%

\end{document}